\documentclass[sigconf, nonacm]{acmart}

\newcommand\vldbdoi{XX.XX/XXX.XX}
\newcommand\vldbpages{XXX-XXX}
\newcommand\vldbvolume{}
\newcommand\vldbissue{}
\newcommand\vldbyear{2026}
\newcommand\vldbauthors{\authors}

\newcommand\vldbtitle{\shorttitle} 
\newcommand\vldbavailabilityurl{URL_TO_YOUR_ARTIFACTS}
\newcommand\vldbpagestyle{plain} 

\usepackage{algorithm}
\usepackage{multirow}
\usepackage{graphicx}
\usepackage{subcaption}

\usepackage{bbding}
\usepackage{pifont}
\usepackage{booktabs}
\usepackage{paralist}
\usepackage{balance}
\usepackage{siunitx}
\usepackage[normalem]{ulem}
\useunder{\uline}{\ul}{}

\usepackage[noend]{algpseudocode}
\usepackage{amsmath}
\usepackage{setspace}
\usepackage[justification=centering]{caption}
\usepackage{xcolor}

\usepackage{amsmath}

\DeclareMathOperator*{\argmin}{arg\,min}

\usepackage{mathtools}

\DeclarePairedDelimiter\floor{\lfloor}{\rfloor}

\usepackage[shortlabels]{enumitem}
\setenumerate[1]{itemsep=0pt,partopsep=0pt,parsep=\parskip,topsep=0.5pt}
\setitemize[1]{itemsep=0pt,partopsep=0pt,parsep=\parskip,topsep=0.5pt}
\setdescription{itemsep=0pt,partopsep=0pt,parsep=\parskip,topsep=0.5pt}

\newcommand\FP{\textsf{FP}}
\newcommand\TFP{\textsf{TFP}}
\newcommand\NTFP{\textsf{nTFP}}
\newcommand\WTFP{\textsf{wTFP}}
\newcommand\DTFP{\textsf{wTFPd}}

\newcommand\MEAN{\textsf{MEAN}}
\newcommand\KNN{\textsf{KNN}}
\newcommand\CD{\textsf{CD}}
\newcommand\MF{\textsf{MF}}
\newcommand\MICE{\textsf{MICE}}
\newcommand\BRITS{\textsf{BRITS}}
\newcommand\SAITS{\textsf{SAITS}}
\newcommand\MPIN{\textsf{MPIN}}

\newcommand\Bafu{\texttt{Water}}
\newcommand\Motion{\texttt{Motion}}
\newcommand\Gas{\texttt{Gas}}

\newcommand\WiFi{\texttt{Wi-Fi}}

\newcommand{\best}[1]{\textbf{#1}}
\newcommand{\secBest}[1]{\uline{#1}}

\newtheorem*{theorem*}{\bf Research Problem}
\newtheorem{lemma}{\bf Lemma}
\newtheorem{definition}{\bf Definition} 
\newtheorem{property}{\bf Property} 
\newtheorem{example}{\bf Example}

\begin{document}

\title{Missing Value Imputation for Sensor Data Streams on Resource-constrained Devices (Extended Version)}







\author{  Xiao Li$^1$ \ \ \  Huan Li$^2$ \ \ \ Varun Pandey$^3$ \ \ \  Hua Lu$^4$ \ \ \  Christian S. Jensen$^4$ \ \ \   Tiantian Liu$^4$ \ \ \  Volker Markl$^5$}
\affiliation{%
  \institution{$^1$ITU Copenhagen, Denmark \hspace{0.1cm} $^2$Zhejiang University, China \hspace{0.1cm} $^3$Technical University of Nuremberg, Germany \hspace{0.1cm} }
  \institution{$^4$Aalborg University, Denmark \hspace{0.1cm} $^5$Technische Universität Berlin, Germany }
  \institution{\fontsize{9}{9}  xliq@itu.dk \hspace{0.2cm} lihuan.cs@zju.edu.cn \hspace{0.2cm} varun.pandey@utn.de \hspace{0.2cm} \{luhua, liutt, csj\}@cs.aau.dk \hspace{0.2cm}   volker.markl@tu-berlin.de }
}

\renewcommand{\authors}{Xiao Li, Huan Li, Varun Pandey, Hua Lu, Christian S. Jensen, Tiantian Liu, and Volker Markl}

\begin{abstract}

Sensor data streams in the Internet of Things (IoT) often encounter missing values due to factors such as sensor instability and transmission failures, which degrade the performance of downstream applications. Meanwhile, many IoT applications are deployed at the edge of the network, where only limited computing resources are available. In such settings, existing imputation methods are infeasible as they demand affluent computing resources. To address this gap, we propose a lightweight imputation framework that exploits the homophily among data instances in a stream to impute their missing values with constant time and space complexities. Initially, we retrospect into the history of a data stream and create a temporal neighbor graph (TNG) to capture the homophily among temporally neighboring data instances. Exploiting this homophily, we propose a temporal feature propagation algorithm with a provably optimal history window. The algorithm maintains a small window over the stream and can provably achieve the same imputation accuracy as when storing and using the entire stream. Moreover, we propose a strategy to dynamically decide the TNG's retrospect length to further enhance the imputation accuracy. Extensive experiments on a typical edge device with multiple real streaming datasets show that our proposals clearly outperform the state-of-the-art imputation methods, incurring at least one order of magnitude lower time and energy costs while achieving higher imputation accuracy.

\end{abstract}

\maketitle

\pagestyle{\vldbpagestyle}
\begingroup\small\noindent\raggedright\textbf{PVLDB Reference Format:}\\
\vldbauthors. \vldbtitle. PVLDB, \vldbvolume(\vldbissue): \vldbpages, \vldbyear.\\
\href{https://doi.org/\vldbdoi}{doi:\vldbdoi}
\endgroup
\begingroup
\renewcommand\thefootnote{}\footnote{\noindent
This work is licensed under the Creative Commons BY-NC-ND 4.0 International License. Visit \url{https://creativecommons.org/licenses/by-nc-nd/4.0/} to view a copy of this license. For any use beyond those covered by this license, obtain permission by emailing \href{mailto:info@vldb.org}{info@vldb.org}. Copyright is held by the owner/author(s). Publication rights licensed to the VLDB Endowment. \\
\raggedright Proceedings of the VLDB Endowment, Vol. \vldbvolume, No. \vldbissue\ %
ISSN 2150-8097. \\
\href{https://doi.org/\vldbdoi}{doi:\vldbdoi} \\
}\addtocounter{footnote}{-1}\endgroup


\section{Introduction}

With the rapid advancement of the Internet of ~Things (IoT), sensor data streams occur widely in application domains such as medical services~\cite{che2018recurrent,yoon2019nets}, hydrology~\cite{rode2016sensors}, meteorology~\cite{tran2012claro,chen2002multi}, and transportation~\cite{abadi2003aurora,mirylenka2015conditional}. 
Due to factors such as transmission failures, low battery levels, and sensor instability~\cite{arous2019recovdb,ren2019skyline,whang2020data}, sensor data streams often contain missing values that occur randomly during the streaming process. Although applications ingesting such sensor streams may continue to operate, missing values can cause deteriorating or ill-defined results~\cite{berti2018discovery,cambronero2017query,ren2019skyline}. 
In mission-critical applications, 
missing values may even result in life-critical alerts or natural disaster warnings being missed, which may incur loss of lives or loss of properties.
Therefore, the imputation of missing values in sensor data streams is of high importance.

{However, recovering missing values in sensor data streams is challenging. First, IoT applications often process data in a continuous manner yielding unbounded sensor data streams. This renders batch-based imputation methods~\cite{cao2018brits,du2023saits,miao2021generative,cini2021multivariate}, which rely on an entire stream for learning, impractical~\cite{khayati2020orbits}. 
Moreover, in mission-critical applications, missing values may need to be imputed immediately after they occur. For example, in one of the datasets that we use, the data stream monitors the water levels in Swiss rivers. Here it is critical to recover missing values in a timely manner; otherwise, there is a risk that late or missing warnings of potential flooding may have catastrophic consequences. In another dataset that we use, the data stream monitors the chemical gas levels in a laboratory; here, missing values must be imputed efficiently and accurately to ensure timely and correct alarms if gas levels exceed safe thresholds.}

Second, IoT applications are increasingly being deployed in edge-computing settings to improve responsiveness to critical tasks, e.g., real-time flood monitoring systems~\cite{sakib2016intelligent, fairuz2020real} and gas leakage detection systems~\cite{jamadagni2019gas} on Raspberry Pi devices. However, edge devices, such as Raspberry Pi~\cite{upton2016raspberry}, often have limited resources (e.g., computing memory or CPU type) compared to centralized cloud computing devices such as servers. This causes existing online imputers for data streams~\cite{khayati2020orbits,li2023missing} to be inapplicable or underperform, as they are designed to work in resource-rich environments. For instance, when we apply a state-of-the-art online imputer \MPIN{}~\cite{li2023missing} to impute an 800-millisecond window of a data stream consisting of 40 data instances, the incurred imputation time cost is only 342 milliseconds if we perform the imputation task on a GPU server with P8 GPU and 24 GB memory. In contrast, when \MPIN{} is deployed on the latest Raspberry Pi 5 device with a quad-core ARM Cortex-A76 CPU and 8 GB memory, the same tasks need 4.6 seconds, much longer than the time window, which makes the method inapplicable on edge devices.


Existing methods for imputing missing values in sensor data streams are either ineffective or inefficient or both under resource constraints. Simple statistical methods like filling-in the mean are fast but fail to capture the dynamics in data streams, causing low accuracy. Batch-based methods~\cite{cao2018brits,du2023saits,miao2021generative, cini2021multivariate,li2023data}, designed to process the entire time series {per imputation cycle}, are unsuitable for unbounded sensor data streams. Although these methods can be adapted incrementally to unbounded streams by using time windows, the resulting performance is not good, as windows fail to provide sufficient training data needed by these methods.
%
Recent online imputers~\cite{khayati2020orbits,li2023missing} that run on servers struggle for efficiency as data streams grow, and they perform poorly in resource-constrained environments, as our evaluation will show (see Sections~\ref{ssec:eva_online_impute} and~\ref{ssec:eva_online_app}).

To the best of our knowledge, no existing imputers can impute missing values in sensor data streams efficiently and effectively in resource-constrained environments (e.g., an edge device). Thus, we propose a framework called \textbf{temporal feature propagation} that is capable of exploiting the homophily among data instances to impute their missing values with constant time and space complexities. The framework is inspired by the feature propagation (\FP{}) algorithm~\cite{rossi2022unreasonable} that exploits homophily in a pre-existing graph to impute missing values in node features.
However, \FP{} is not readily applicable to our setting. On the one hand, \FP{} works on a pre-existing, static, and homophilic graph, whereas data streams evolve continuously, requiring costly frequent graph updates. On the other hand, FP is designed for resource-rich environments and requires an entire graph as input for data imputation.

To overcome these shortcomings in our setting, we propose multiple key designs. First, by retrospecting into the history of the data stream, we construct a temporal neighbor graph (TNG)  to capture temporally neighboring instances' homophily, which can be exploited in imputation~\cite{rossi2022unreasonable,li2023missing}. 
The TNG possesses certain properties that enable us to avoid costly frequent graph updates, and the TNG is more robust at capturing homophily in the presence of missing values than are graphs derived from distance, e.g., Euclidean distance-based KNN graphs~\cite{zhu2002learning,zhu2003semi}.
Second, to exploit the homophily in the TNG, we propose a window-based temporal feature propagation algorithm ({\WTFP{} for short}) with a provably optimum history window. The algorithm maintains a small window of the history data stream and can provably achieve the same imputation results as can be achieved when using the entire data stream.
We also cover how to derive the range of the optimum history window's length in practice. 
Additionally, we show that by doing so, we reduce the time and space complexities of temporal feature propagation from quadratic to constant. This contributes to making our method more suitable for resource-constrained environments than state-of-the-art online imputers.
Third, we integrate \WTFP{} with a strategy that decides the retrospect length of TNG dynamically according to data sparsity in a window. This variant, called \DTFP{}, further improves imputation accuracy.

In summary, the main contributions are as follows:
\begin{itemize}[leftmargin=*]
    \item We design a temporal neighbor graph (TNG) by retrospecting {into} the history of the data stream to capture the homophily among data instances {efficiently}.
    \item We propose a temporal feature propagation algorithm with a provably optimum history window (\WTFP{}) {that exploits TNG for data imputation with constant time and space complexities}. 
    \item We introduce \DTFP{} by integrating \WTFP{} with a strategy to decide the retrospect length of TNG dynamically according to window sparsity, further improving imputation accuracy.
    \item {We report on extensive experiments, offering evidence that both \WTFP{} and \DTFP{} are more effective and efficient in resource-constrained environments than state-of-the-art competitors}.
\end{itemize}

{The rest of the paper is organized as follows. Section~\ref{sec:preliminary} gives preliminaries and the research problem. 
Section~\ref{sec:temporel_fp} details our lightweight online imputation framework. Section~\ref{sec:dynamic_tfp} presents the strategy of dynamic retrospect length.
Section~\ref{sec:experiments} reports on experiments. Section~\ref{sec:related} reviews related work. 
Section~\ref{sec:conclu} concludes the paper.}

\section{Preliminaries}
\label{sec:preliminary}

Section~\ref{ssec:notation} presents the data representation and defines the problem in this study.
Section~\ref{ssec:revisit} revisits the feature propagation technique~\cite{rossi2022unreasonable}.
The frequently used notation is listed in Table~\ref{tab:notation}.

\begin{table}[!htbp]
\centering
\small
\caption{Notation.}
\label{tab:notation}
\renewcommand{\arraystretch}{0.8}
\begin{tabular}{c|l}
\toprule
{Symbol} & {Description} \\ \midrule
$\mathbf{x}$ & sensor data instance \\
${X}$ & sensor data stream \\
${M}$ & mask for sensor data stream \\
$\Delta{X}$ & incremental sensor data instances \\
$n$ & the number of instances in the stream \\
$p$ & the number of incremental instances \\
$\tau$ & the number of temporal neighbors in retrospect\\
$\mathtt{T}$ & the length of the optimum history window \\
$r_w$ &  the data sparsity in a data window\\

\bottomrule
\end{tabular}
\end{table}

\subsection{Research Problem}
\label{ssec:notation}

We formally define sensor data and streams as follows.

\begin{definition}[Sensor Data Instance]
A \emph{sensor data instance} is denoted as a $\mathtt{D}$-dimensional vector $\mathbf{x} \in \mathbb{R}^\mathtt{D} (\mathtt{D} \geq 1)$, in which each dimension (i.e., attribute) $\mathbf{x}[d]$ ($1 \leq d \leq \mathtt{D}$) is a sensor reading. 
\end{definition}

For brevity, we use ``instance'' to denote a multi-dimensional sensor data instance $\mathbf{x}$. The dimensions in $\mathbf{x}$ may have homogeneous or heterogeneous attribute values.

\begin{definition}[Sensor Data Stream]
A \emph{sensor data stream} denoted as a matrix ${X}\in \mathbb{R}^{n\times \mathtt{D}}$ is an unbounded, time-ordered sequence of sensor data instances, i.e., ${X} = [\mathbf{x}_1, \ldots, \mathbf{x}_n]$, where $n \rightarrow \infty$ corresponds to the time index~\footnote{In our problem setting, a stream can be either periodic or aperiodic.}. 
We use ${X}_{n-\mathtt{T}:n} = [ \mathbf{x}_{n-\mathtt{T}+1}, \ldots, \mathbf{x}_{n-1}, \mathbf{x}_{n} ] $ to refer to the latest $\mathtt{T}$ instances that have appeared in the stream.
\end{definition}

A sensor data stream may be produced by sensor nodes at the edge of a network. Due to factors such as sensor instability and transmission failures~\cite{arous2019recovdb,ren2019skyline,whang2020data}, missing values may occur in the instances in a sensor data stream. To indicate them, we use a mask for a sensor data stream as follows.

\begin{definition}[Mask for Sensor Data Stream]
Given a sensor data stream ${X}$, its corresponding \emph{mask} ${M}$ is a binary matrix with the same shape as ${X}$. For $i \in \{1, \ldots, n\}$, $d \in \{1, \dots, \mathtt{D}\}$, we have:
\begin{equation}
{M}[i,d] = 
\begin{cases}
0, \;\;\;{X}[i,d]~\text{is missing}; \\
1, \;\;\;\text{otherwise}.
\end{cases}
\end{equation}
In particular, ${M}_{n-\mathtt{T}:n}$ is the mask of the slice ${X}_{n-\mathtt{T}:n}$ of the stream. 
\end{definition}

Due to the existence of missing values in a sensor data stream, a mask ${M}$ tends to be sparse, thus containing many zeros.
This sparseness can impair or even disable online analytical tasks and real-time IoT applications~\cite{berti2018discovery, cambronero2017query, ren2019skyline}.  
Therefore, it is attractive to be able to perform online imputation of missing values in sensor data streams.
%
Given the continuous and unbounded nature of sensor data streams, we focus on imputing missing values incrementally. Specifically, the imputation is applied to each $p$-sized incremental part $\Delta {X} = [\mathbf{x}_{n+1}, \ldots, \mathbf{x}_{n+p}]$ given the stream ${X} =[\mathbf{x}_1, \mathbf{x}_2, \ldots, \mathbf{x}_n]$ ($p \ll n$) {at each imputation cycle}.
We also address resource constraints, which are particularly common in edge deployments.
The problem is defined as follows.

\begin{theorem*}[Lightweight Online Imputation of Sensor Data Streams]
Given a continuous stream ${X} = [\mathbf{x}_1, \ldots, \mathbf{x}_n]$ $(n \rightarrow \infty)$, our goal is to efficiently and effectively impute missing values for its $p$ ($p\ll n$) incremental data instances, i.e., $\Delta {X} = [\mathbf{x}_{n+1}, \ldots, \mathbf{x}_{n+p}]$, {in a resource-constrained environment}. 
\end{theorem*}

A recent study~\cite{khayati2020orbits} proposes a matrix-based method to imputing $\Delta {X}$ based on the decomposition of the merged matrix $({X} + \Delta {X})$.
However, its $\mathcal{O}(n)$ time and space complexity renders it unsuitable for resource-constrained environments as $n \rightarrow \infty$.
Instead, we aim to develop a solution with constant $\mathcal{O}(1)$ complexity for both time and space, even as the stream grows.

To do so, we leverage the concept of \emph{homophily} for data imputation. Intuitively, instances in the stream may exhibit homophily (or similarity), which can be exploited to impute missing values in new data instances. Our solution draws inspiration from a recent work on \textbf{feature propagation}~\cite{rossi2022unreasonable}, which imputes missing values in node features in a pre-existing graph by leveraging homophily among the graph nodes.
We proceed to introduce the background knowledge on feature propagation.

\subsection{Revisiting Feature Propagation}\label{ssec:revisit}

\begin{figure}[!ht]
\centering
\includegraphics[width=0.9\columnwidth]{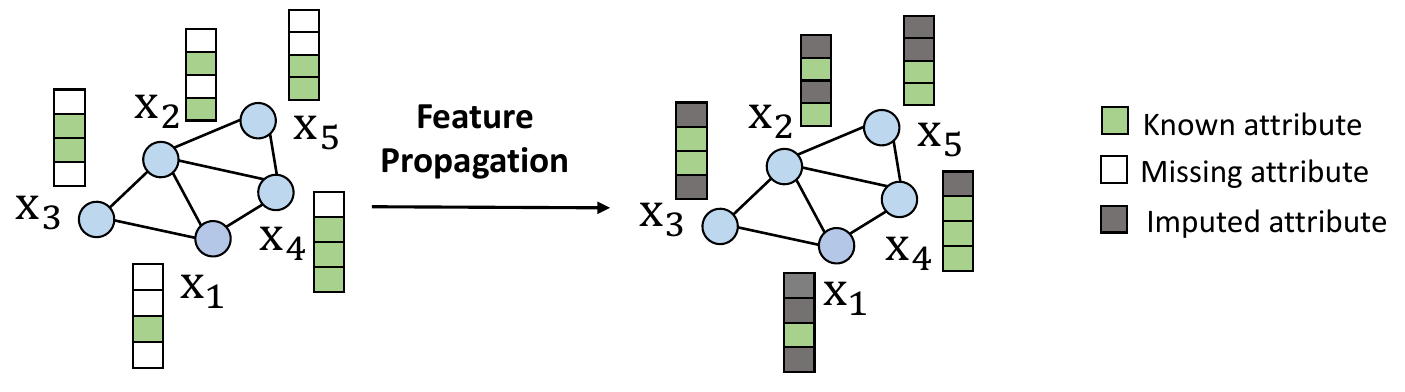}
\caption{An example of feature propagation (\FP{}).}
\label{fig:fp}
\end{figure}

The feature propagation (\FP{}) algorithm~\cite{rossi2022unreasonable} estimates the missing feature values of the nodes on a graph $G(V, E)$, where each node $v_i \in V$ has a $\mathtt{D}$-dimensional feature vector $\mathbf{x}_i \in \mathbb{R}^\mathtt{D}$ ($i\in \{1, \ldots, |V|\}$) and each pair of relevant nodes $v_i$ and $v_j$ is connected by an edge $e_{ij} \in E$.
If attributes in $\mathbf{x}_i$ are missing, they are represented by a binary vector $\mathbf{m}_i \in \{0,1\}^\mathtt{D}$, where 1 denotes observed (known) values and 0 denotes missing values.
We use matrices ${X} \in \mathbb{R}^{|V|\times \mathtt{D}}$ and $M \in \{0,1\}^{|V|\times \mathtt{D}}$ to represent all node features and their missing values, respectively~\footnote{With a slight abuse of notation, matrix $X$ and mask $M$ are considered static here, unlike in our streaming setting.}.
Figure~\ref{fig:fp} provides an example of \FP{} with nodes $\mathbf{x}_1$ to $\mathbf{x}_5$, where the full graph with missing node features is fed into \FP{} algorithm that in turn outputs a graph with missing node features imputed.
%
%

Let $\mathbf{A}$ be the adjacency matrix of graph $G(V, E)$, where $\mathbf{A}_{ij} = 1$ if an edge $e_{ij} \in E$ exists and $0$ otherwise. 
Further, we have the diagonal degree matrix $\mathbf{D} = \operatorname{diag}(\sum\nolimits_i \mathbf{A}_{i1}, \ldots,$ $\sum\nolimits_i \mathbf{A}_{i|V|})$ and the normalized adjacency matrix $\Tilde{\mathbf{A}} = \mathbf{D}^{-\frac{1}{2}}\mathbf{A}\mathbf{D}^{-\frac{1}{2}}$.  
To impute missing values in $X$, the \FP{} algorithm assumes \emph{feature homophily} --- the feature of each node is similar to those of its neighbor nodes. This homophily is quantified using the following \emph{Dirichlet energy function}:
\begin{equation}
    \mathcal{L}(X, G) = \frac{1}{2} \sum\nolimits_{ik} \Tilde{\mathbf{A}}_{ik}(\mathbf{x}_i - \mathbf{x}_k)^2
\end{equation}
where $\Tilde{\mathbf{A}}_{ik}$ is an entry in $\Tilde{\mathbf{A}}$. 
Minimizing this energy promotes feature homophily in $G$, aiding in imputing missing values in $X$.



While the Dirichlet energy function is convex, obtaining the closed-form solution to minimize it, i.e., $\min_{\mathbf{x}_i, \mathbf{x}_k} \mathcal{L}(X, G)$, involves a complex matrix inverse operation. 
To avoid this, \FP{} adopts an efficient iterative approach, consisting of two steps per iteration:
\begin{equation}\label{equ:fp_multi_adj_matrix}
    \Tilde{X}^{(l+1)} \leftarrow \Tilde{\mathbf{A}} \cdot X^{(l)}
\end{equation}
\begin{equation}\label{equ:fp_bound_cond_matrix}
    X^{(l+1)} \leftarrow  X^{(0)} \odot M + \Tilde{X}^{(l+1)} \odot (\mathbf{1} - M)
\end{equation}
Initially, the features ($X$) are multiplied by the normalized adjacency matrix to obtain the imputed features, i.e., $\Tilde{X}$ (see Equation~\ref{equ:fp_multi_adj_matrix}). 
The missing values in $X$ can be initialized randomly. The subsequent step (Equation~\ref{equ:fp_bound_cond_matrix}) enforces a bound condition to reset the known attributes to their original values. 
A previous study~\cite{rossi2022unreasonable} shows that with only 40 iterations, the imputation process converges to an optimal state, demonstrating desirable efficiency and effectiveness.

Although the \FP{} algorithm is renowned for its theoretical efficacy in missing value imputation, its focus is on imputing node features in a pre-existing, static, and homophilic graph. In contrast, our objective is to impute missing values in streaming-in data instances. 
First, in such streams, there is no predefined graph that captures homophily. 
Second, as new data instances continuously flow in, representing the data stream as a graph would result in an ever-expanding set of graph nodes. 
Last but not least, \FP{} operates optimally in resource-rich environments, where the entire graph can reside in memory --- a luxury not afforded by resource-constrained settings. Hence, our problem necessitates a markedly different solution approach.

\section{Lightweight Online Imputation}
\label{sec:temporel_fp}

{Next, we formally introduce our proposed online imputation framework. Section~\ref{ssec:tem_neighbor_graph} covers the temporal neighbor graph (TNG) that captures homophily among data instances. 
Section~\ref{ssec:tfp} introduces a naive temporal feature propagation (\NTFP{}) method that continuously imputes missing values for incremental instances in a stream.
Section~\ref{ssec:wtfp} presents a window-based \TFP{} (\WTFP{}) that significantly reduces data stream storage while achieving optimal imputation accuracy. 
Section~\ref{ssec:complexity} analyzes the complexity of \NTFP{} and \WTFP{}.}

\subsection{Temporal Neighbor Graph (TNG)}
\label{ssec:tem_neighbor_graph}

%
\FP{}'s success relies on the homophilic graph assumption that each node is similar to its neighboring nodes.
Intuitively, we can build a KNN or radius-based \emph{similarity graph}~\cite{zhu2002learning,zhu2003semi} using pairwise distances of data instances. 
However, these methods exhibit quadratic time complexity, which is infeasible for high-speed streams. 
More importantly, missing values of data instances can compromise distance computations, resulting in distorted similarity scores. 


Instead, we propose a homophily-preserving temporal neighbor graph (TNG) that can be built efficiently. 
When a new data instance $\mathbf{x}_n$ emerges in the stream, it generally exhibits homophily with the closest preceding instances. 
Therefore, upon encountering $\mathbf{x}_n$, we connect it to each instance within its \textbf{$\tau$-retrospect} $[\mathbf{x}_{n-\tau}, \ldots, \mathbf{x}_{n-1}]$. 
The formalization of TNG is as follows.

\begin{definition}[$\tau-$Temporal Neighbor Graph] 
A sensor data stream ${X}$ can be represented as a dynamic graph $\mathcal{G}_\tau^n = G(V^n, E^n, W^n)$, where each incoming instance is a node and is connected to its preceding $\tau$ instances (nodes) in the stream:
\begin{enumerate}[leftmargin=*]
\item Node set $V^n=\{\mathbf{x}_1, \ldots, \mathbf{x}_n\}$.

\item Edge set $E^n = \{ (\mathbf{x}_1, \mathbf{x}_2), \ldots, (\mathbf{x}_1, \mathbf{x}_\tau), (\mathbf{x}_2, \mathbf{x}_3), \ldots, (\mathbf{x}_{n-1},
\mathbf{x}_n)\}$.


\item Edge weights $W^n = \{w_{ij}\}$: For adjacent instances $\mathbf{x}_i$ and $\mathbf{x}_j$, the weight $w_{ij}$ is 1; otherwise, $w_{ij} = 0$.

\end{enumerate}
The adjacency matrix for $\mathcal{G}_\tau^n$ is denoted as $\mathbf{A}_\tau^n = \{a_{ij}\}$ with $a_{ij} = w_{ij}$. For a count-based window $[n-\mathtt{T}, n]$, the TNG for the data stream ${X}_{n-\mathtt{T}: n}$ is denoted as $\mathcal{G}_\tau^{n-\mathtt{T}: n}$ with adjacency matrix $\mathbf{A}_\tau^{n-\mathtt{T}:n}$.
\end{definition}

Creating a TNG requires only $\tau$ local operations for each incoming instance, making it significantly more efficient than building a distance-based similarity graph. 
%
Notably, we represent adjacency using a binary notation, eliminating the use of distances as weights since missing values can render distances inaccurate.

\begin{figure}[!ht]
\centering
\includegraphics[width=0.8\columnwidth]{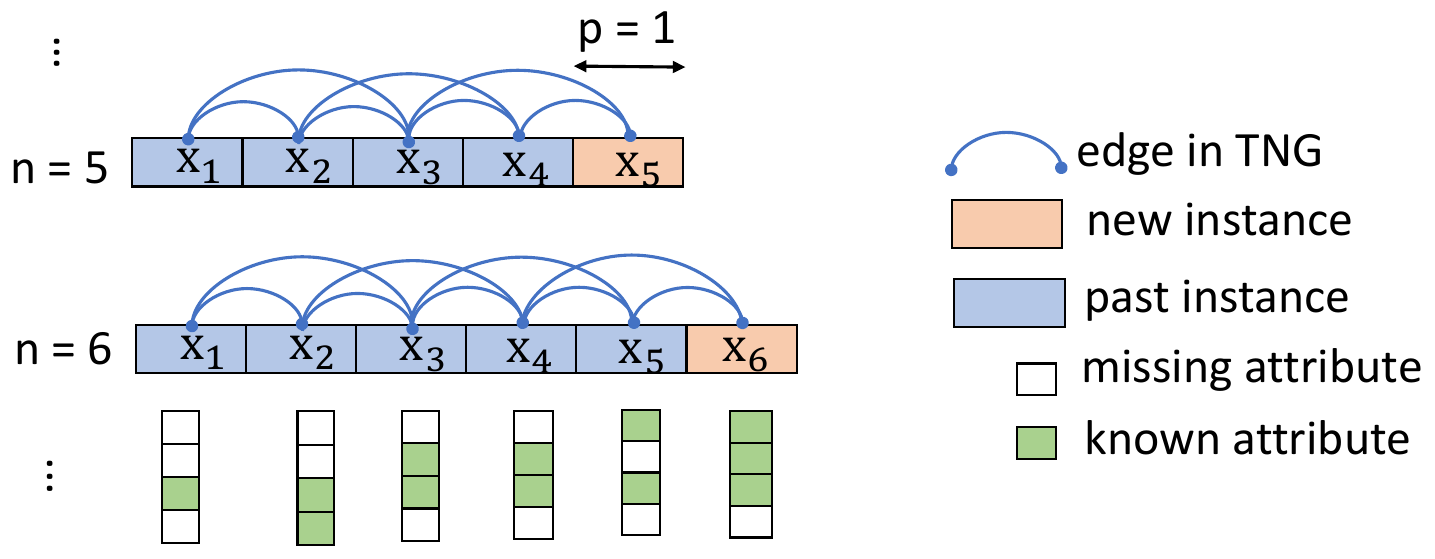}
\caption{An illustration of temporal neighbor graph ($\tau = 2$).}
\label{fig:temporal_graph}
\end{figure}

 
\begin{example}\label{exp:TNG}

{Figure~\ref{fig:temporal_graph} exemplifies the update of a TNG from $n=5$ to $n=6$ with $p=1$. At $n=5$, 
 $\mathbf{x}_5$ occurs in the stream and is directly connected with $\mathbf{x}_3$ and $\mathbf{x}_4$ given that $\tau=2$. Likewise, at $n=6$, $\mathbf{x}_5$ becomes an old instance; $\mathbf{x}_6$ is new and connected with $\mathbf{x}_4$ and $\mathbf{x}_5$.} 

\end{example}

{Next, we identify a key property of the TNG $\mathcal{G}_\tau^n$, which is fundamental for effective and efficient missing value imputation.}

\begin{property}[Subgraph]\label{prop:subgraph}
    The TNG at the ($n-1$)-th timestep, $\mathcal{G}_\tau^{n-1}$, is a subgraph of that at the $n$-th timestep, formally $\mathcal{G}_\tau^{n-1} \subset \mathcal{G}_\tau^{n}$.
\end{property}

This property is intuitive: each new instance adds $\tau$ local connections to the existing subgraph $\mathcal{G}_\tau^{n-1}$, preserving its structure. 
As a result, all instances in the entire stream are implicitly connected, enabling new instances to exploit the historical homophily for imputing their missing values. 




\subsection{Naive \TFP{} (\NTFP{})}
\label{ssec:tfp}

{The TNG captures the homophily among {streaming}-in data instances.
To leverage this for imputing the $p$ new instances, a {naive} approach is to apply feature propagation (\FP{}) on the TNG by minimizing the Dirichlet energy (see Section~\ref{ssec:revisit}).
However, as new instances continuously appear in the stream, the TNG evolves as well, necessitating \FP{} on the updated TNG at each {imputation} circle. 
We refer to this approach as \textbf{naive temporal feature propagation} or \textbf{naive \TFP{}} (\NTFP{}). The imputation procedure of \NTFP{} is}
\begin{equation}\label{equ:temporal_diri}
 \begin{aligned}
 & \Delta \Tilde{X} = \argmin\nolimits_{\Delta {X}} \mathcal{L}({X} + \Delta {X}, \mathcal{G}_\tau^{n+p}), \,\,\,\,\,\,\,\,\, \text{where} \\
 & \mathcal{L}({X}+\Delta {X}, \mathcal{G}_\tau^{n+p}) = \frac{1}{2}\sum\nolimits_{(\mathbf{x}_i, \mathbf{x}_j) \in E^{n+p}}  \mathbf{\Tilde{\mathbf{A}}}_{ij}(\mathbf{x}_i - \mathbf{x}_j)^2 \\
 \end{aligned}
\end{equation}
where $\Delta X$ is the incremental instances and $\Delta \Tilde{X}$ is the corresponding imputed result that achieves the minimized Dirichlet energy.

\begin{figure}[!ht]
\centering
\includegraphics[width=\columnwidth]{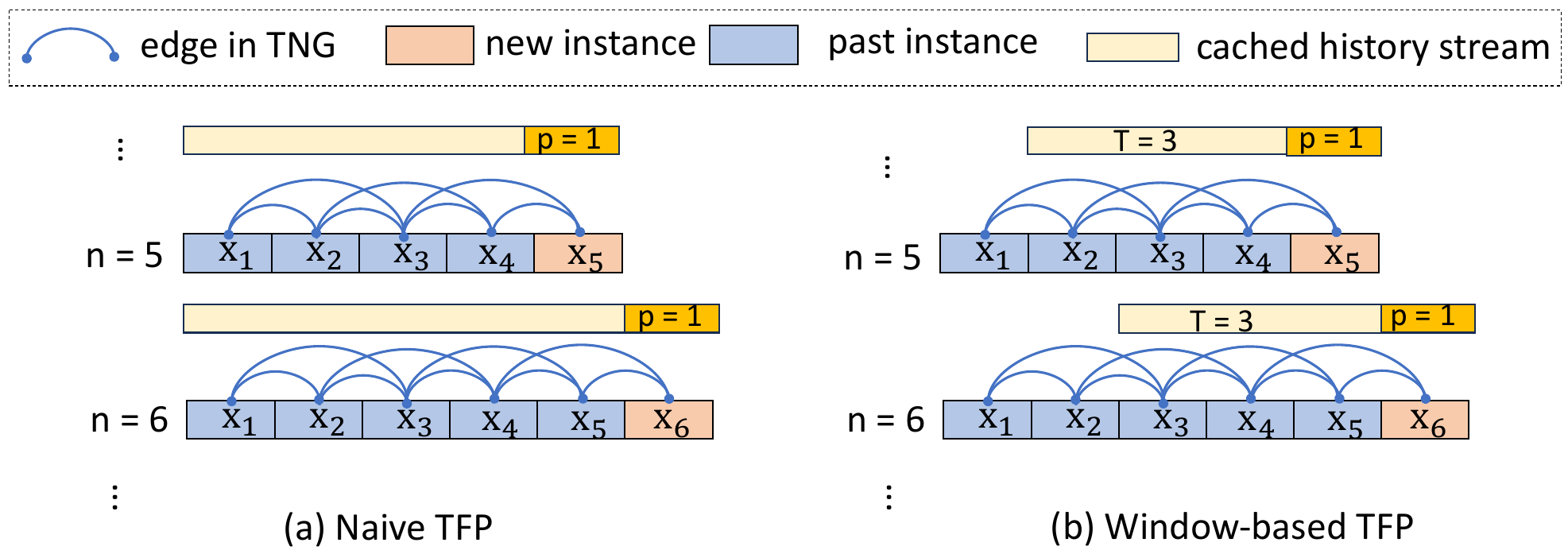}
\caption{An illustration of temporal feature propagation.}
\label{fig:tfp_FRAME}
\end{figure}

\begin{example}
{Continuing Example~\ref{exp:TNG}, Figure~\ref{fig:tfp_FRAME} (a) depicts how \NTFP{} exploits the historical homophily from the entire data stream (and the whole TNG) for continuous data imputation. For instance, at $n=5$, \NTFP{} exploits the whole TNG composed of $\mathbf{x}_1 - \mathbf{x}_5$ to impute the missing values in $\mathbf{x}_5$. At $n=6$, \NTFP{} exploits the whole TNG composed of $\mathbf{x}_1 - \mathbf{x}_6$ to impute the missing values in $\mathbf{x}_6$. As we can see, \NTFP{} necessitates caching the entire stream for exploiting homophily.
}
\end{example}

Let ${X}_{n+p} = {X}+\Delta {X}$ in the streaming setting.
The two-step iterative solution for \NTFP{}, similar to \FP{}, is as follows.
\begin{equation}\label{equ:multi_adj_matrix}
    \Tilde{{X}}_{n+p}^{(l+1)} \leftarrow  \Tilde{\mathbf{A}}_\tau^{n+p} \cdot {X}_{n+p}^{(l)}
\end{equation}
\begin{equation}\label{equ:bound_cond_matrix}
    {X}_{n+p}^{(l+1)} \leftarrow  {X}_{n+p}^{(0)} \odot {M}_{n+p} + \Tilde{{X}}_{n+p}^{(l+1)} \odot (\mathbf{1} - {M}_{n+p})
\end{equation}

The \NTFP{} scheme {needs to store the entire stream, which is infeasible} for resource-constrained environments when $n$ grows large, especially as $n \rightarrow \infty$. 
Therefore, we employ a time window $\mathtt{T}$ to cache recent instances {for imputing $\Delta {X}$}, as shown in Figure~\ref{fig:tfp_FRAME}~(b). 
This reduces memory consumption for stream storage but also {shrinks the TNG for homophily exploitation. A smaller TNG with a shorter history may lower imputation accuracy}. 
{To contend with this, we proceed to design an optimum history window mechanism that helps maintain imputation accuracy while only using a small portion of the historical data stream. Accordingly, the \TFP{} enhanced with this mechanism is called window-based \TFP{} (\WTFP{}).}

\subsection{Window-based \TFP{} (\WTFP{})}
\label{ssec:wtfp}

\noindent\textbf{Theoretical Foundation}.
{We start with a series of lemmas that serve as the foundation of the optimum history window mechanism.}

\begin{lemma}[Node-wise Transform of \NTFP{}]\label{lemma:node_fp}
For a given instance (or node) $\mathbf{x}_i$, the \NTFP{} procedure (see Equations~\ref{equ:multi_adj_matrix} and~\ref{equ:bound_cond_matrix}) {performs} an iterative weighted sum of all values from its temporal neighbors $\mathcal{N}_i$, {and then resets} the known values to their original states:
\begin{equation}\label{equ:node_level_fp}
\mathbf{\tilde{x}}_i^{(l+1)}\leftarrow  \sum\nolimits_{\mathbf{x}_j \in {\mathcal{N}_i}} \Tilde{\mathbf{A}}_{ij} \cdot \mathbf{x}_j^{(l)}
\end{equation} 
\begin{equation}\label{equ:node_fp_bound}
\mathbf{x}_i^{(l+1)} \leftarrow  \mathbf{x}_i^{(0)} \odot \mathbf{m}_i +  \mathbf{\tilde{x}}_i^{(l+1)} \odot (\mathbf{1} - \mathbf{m}_i)
\end{equation}
\end{lemma}

\begin{proof}
Consider Equation~\ref{equ:multi_adj_matrix} first.
For ease of presentation, we denote $\Tilde{\mathbf{A}} = \Tilde{\mathbf{A}}_\tau^{n+p}$ and omit the iteration index $l$. Accordingly, Equation~\ref{equ:multi_adj_matrix} can be decomposed in a node-wise form:
\begin{equation*}
\Big( \Tilde{{X}}_{n+p} = [\mathbf{\Tilde{x}}_1, \ldots, \mathbf{\Tilde{x}}_{n+p}]^\top \Big) = [\Tilde{\mathbf{A}}_{1:}, \ldots, \Tilde{\mathbf{A}}_{n+p:}]^\top [\mathbf{x}_1, \ldots, \mathbf{x}_{n+p}]^\top
\end{equation*}
where $\Tilde{\mathbf{A}}_{i:}$ refers to the $i$-th ($i = 1, \ldots, n+p$) row of the normalized adjacent matrix $\Tilde{\mathbf{A}}$.
Thus, for any instance $\mathbf{x}_i$, we have its result $\mathbf{\Tilde{x}}_i = \Tilde{\mathbf{A}}_{i:} \cdot [\mathbf{x}_1, \ldots, \mathbf{x}_{n+p}]^\top = \sum\nolimits_{\mathbf{x}_k \in {\mathcal{N}_i}} \Tilde{\mathbf{A}}_{ik} \mathbf{x}_k$. 
Namely, Equation~\ref{equ:multi_adj_matrix} is equivalent to Equation~\ref{equ:node_level_fp} from a node-wise view. 
Likewise, Equation~\ref{equ:bound_cond_matrix} can be expanded as: 
\begin{equation*}
\begin{aligned}
 \Big( {X}_{n+p} & = [\mathbf{x}_1, \ldots, \mathbf{x}_{n+p}]^\top \Big) = [\mathbf{x}_1^{(0)}, \ldots, \mathbf{x}_{n+p}^{(0)}]^\top \odot [\mathbf{m}_1, \ldots, \mathbf{m}_{n+p}]^\top \\
 & + [\mathbf{\Tilde{x}}_1, \ldots, \mathbf{\Tilde{x}}_{n+p}]^\top \odot [(\mathbf{1}-\mathbf{m}_1), \ldots, (\mathbf{1}-\mathbf{m}_{n+p})]^\top \\
\end{aligned}
\end{equation*}
Giving $\odot$ the element-wise product, any node $\mathbf{x}_i$ has $\mathbf{x}_i = \mathbf{x}_i^{(0)} \odot \mathbf{m}_i +  \mathbf{\tilde{x}}_i \odot (\mathbf{1} - \mathbf{m}_i)$.
Thus, Equation~\ref{equ:node_fp_bound} holds.
\end{proof}

Lemma~\ref{lemma:node_fp} reveals that imputing a target instance in \NTFP{} is an iterative aggregation of that instance's temporal neighbors followed by restoring its known values. 

\begin{figure}[!ht]
\centering
\includegraphics[width=0.9\columnwidth]{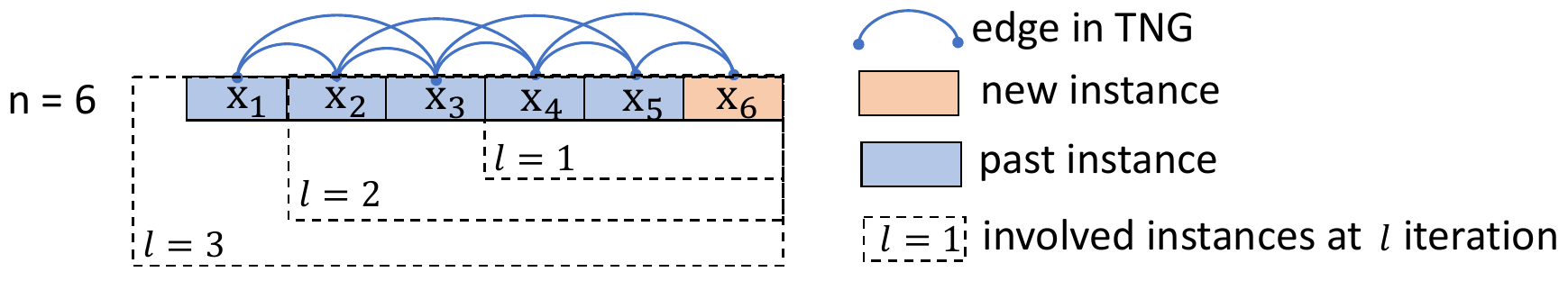}
\caption{An illustration of node-wise \NTFP{}.}
\label{fig:node_tfp}
\end{figure}

\begin{example}
Figure~\ref{fig:node_tfp} depicts how node $\mathbf{x}_6$ uses node-wise \NTFP{} to impute its missing values.
In the first iteration (i.e., $l=1$), $\mathbf{x}_6$ aggregates data from $\mathbf{x}_4$ and $\mathbf{x}_5$ based on Equation~\ref{equ:node_level_fp}. 
In the second iteration ($l=2$), $\mathbf{x}_6$ indirectly incorporates information from $\mathbf{x}_2$ and $\mathbf{x}_3$ due to their influence on $\mathbf{x}_4$ or $\mathbf{x}_5$ {at the first iteration}.
With {both iterations}, $\mathbf{x}_6$ {leverages} more historical data for imputation.
\end{example}

\vspace*{-5pt}

\begin{lemma}
[Existence of an Optimum History Window]\label{lemma:bd_existence}
There exists an integer value $\mathtt{T}$ such that by utilizing only the historical data in the window $[n-\mathtt{T}, n]$, denoted as ${X}_{n-\mathtt{T}:n}$ (or its TNG form $\mathcal{G}_\tau^{n-\mathtt{T}:n}$), the same imputation results for new data instances $\Delta {X}$ can be achieved as using the entire TNG $\mathcal{G}_\tau^{n+p}$. This is formalized as
\begin{align}
\label{equ:temporal_fp_equ_1}
& \argmin\nolimits_{\Delta X} \mathcal{L}({X} + \Delta {X}, \mathcal{G}_\tau^{n+p}) = \\
\label{equ:temporal_fp_equ_2}
& \argmin\nolimits_{\Delta X} \mathcal{L}({X}_{n-\mathtt{T}:n} + \Delta {X}, \mathcal{G}_\tau^{n-\mathtt{T}:n+p})
\end{align}
\end{lemma}

\begin{proof}
Based on Lemma~\ref{lemma:node_fp}, Equation~\ref{equ:temporal_fp_equ_1} can be solved by the node-wise two-step iteration in Equations~\ref{equ:node_level_fp} and~\ref{equ:node_fp_bound}. 
As Equation~\ref{equ:node_fp_bound} is a self-contained operation that does not involve other instances in the stream, we focus on the derivation of Equation~\ref{equ:node_level_fp}. For simplicity, supposed $p = 1$ and thus $\Delta X = \{ \mathbf{x}_{n+1}\}$. Also, let the retrospect length $\tau = 2$ and thus the neighbors of $\mathbf{x}_{n+1}$ are $\mathcal{N}_{n+1} = \{ \mathbf{x}_{n-1}, \mathbf{x}_{n} \}$. To impute the missing values in $\Delta X$ (i.e., $\mathbf{x}_{n+1}$), in the first iteration of Equation~\ref{equ:node_level_fp} we get:
\begin{equation}
\mathbf{\tilde{x}}_{n+1}^{(1)} 
= \Tilde{\mathbf{A}}_{n+1,{n-1}} \mathbf{x}_{n-1}^{(0)} 
+ \Tilde{\mathbf{A}}_{n+1,{n}} \mathbf{x}_{n}^{(0)} 
\end{equation}
where only $\mathbf{x}_{n}^{(0)}$ and $\mathbf{x}_{n-1}^{(0)}$ are involved from the historical instances for imputing $\mathbf{x}_{n+1}$. Likewise, in the second iteration:
\begin{equation}
\mathbf{\tilde{x}}_{n+1}^{(2)} 
= \Tilde{\mathbf{A}}_{n+1,{n-1}} \mathbf{x}_{n-1}^{(1)} 
+ \Tilde{\mathbf{A}}_{n+1,{n}} \mathbf{x}_{n}^{(1)} 
\end{equation}
where the current values of $\mathbf{x}_{n-1}$ and $\mathbf{x}_{n}$ have been changed to:
$$
\mathbf{\tilde{x}}_{n}^{(1)} 
= \Tilde{\mathbf{A}}_{{n},n-2} \mathbf{x}_{n-2}^{(0)} 
+ \Tilde{\mathbf{A}}_{{n},n-1} \mathbf{x}_{n-1}^{(0)}
+ \Tilde{\mathbf{A}}_{n,n+1} \mathbf{x}_{n+1}^{(0)}
$$
$$
\mathbf{\tilde{x}}_{n-1}^{(1)} 
= \Tilde{\mathbf{A}}_{{n-1},n-3} \mathbf{x}_{n-3}^{(0)} 
+ \Tilde{\mathbf{A}}_{{n-1},n-2} \mathbf{x}_{n-2}^{(0)} 
+ \Tilde{\mathbf{A}}_{n-1,{n}} \mathbf{x}_{n}^{(0)} 
+ \Tilde{\mathbf{A}}_{n-1,{n+1}} \mathbf{x}_{n+1}^{(0)} 
$$

It is noteworthy that two more and older instances are involved, i.e., $\mathbf{x}_{n-3}^{(0)}$ and $\mathbf{x}_{n-2}^{(0)}$.
Generally, at each later iteration, $\tau$ more historical instances will be used for the imputation. 
Due to the convexity of the minimizer problem in Equation~\ref{equ:temporal_diri}, the imputation of $\mathbf{x}_{n+1}$ will converge after a few iterations,
 meaning that the entire process only involves a limited number of historical instances before convergence.
Hence, if we use a window length $\mathtt{T}$ that includes all instances needed for convergence, or in other words the partial TNG $\mathcal{G}_\tau^{n-\mathtt{T}:n+p}$,
the imputation accuracy will be the same as if we use the full TNG $\mathcal{G}_\tau^{n+p}$.
Thus, Lemma~\ref{lemma:bd_existence} holds for $p=1$ and $\tau=2$. The same reasoning applies to other $\tau$ or $p$ values.
\end{proof}

Lemma~\ref{lemma:bd_existence} enables us to avoid storing the entire stream in \NTFP{} while still achieving the same imputation results.
As a result, we can significantly reduce both memory and time costs for imputing $\Delta {X}$ (to be analyzed in Section~\ref{ssec:complexity}).

\begin{lemma}[Range of Optimum History Window Length $\mathtt{T}$]\label{lemma:bd_value}
Given the retrospect length $\tau$ for the TNG and the number $\mathtt{L}$ of iterations for convergence, the length $\mathtt{T}$ of the optimum history window satisfies $\mathtt{T} \in [\mathtt{L}, \mathtt{L}\tau]$.
\end{lemma}

\begin{proof}

{The proof of Lemma~\ref{lemma:bd_existence} shows that, in order to impute $\Delta {X}$, each additional iteration needs to include $\tau$ more data instances from the history of the data stream. 
Thus, $\mathtt{L}$ iterations at convergence will involve a total of $\mathtt{L} \tau$ instances. This means that the upper bound of $\mathtt{T}$ is $\mathtt{L}\tau$. 
However, involving an instance does not necessarily mean it contributes much to the imputation of the targeted instances, as a distant instance may share low homophily with the targeted instances. Therefore, for the lower bound, we consider only the single nearest neighbor instead of $\tau$ temporal neighbors at each iteration. Accordingly, $\mathtt{L}$ iterations involve at least $\mathtt{L}$ instances from the data stream. Hence, $\mathtt{T}$ falls in the range of $[\mathtt{L}, \mathtt{L}\tau]$.}
\end{proof}

Lemma~\ref{lemma:bd_value} identifies the range of an optimum history window length $\mathtt{T}$, essential for achieving optimal imputation results.
Determining an appropriate $\mathtt{T}$ is crucial.
While setting $\mathtt{T} = \mathtt{L}\tau$ ensures optimal performance in practice, it is not always necessary to utilize $\mathtt{L}\tau$ instances, since distant temporal neighbors contribute minimally to imputing $\Delta {X}$ at each iteration. 
Hence, the practical value of $\mathtt{T}$ tends to approximate its lower bound $\mathtt{L}$, as we will demonstrate in Section~\ref{sssec:opt_window}.
A recent study~\cite{rossi2022unreasonable} shows that $\mathtt{L}$ is typically around 40 for feature propagation to converge in various settings.

\smallskip
\noindent\textbf{Computing Adjacency Matrix.} {Based on the above analysis, we use a window-based \TFP{} (i.e., Equation~\ref{equ:temporal_fp_equ_2}) to replace the naive \TFP{} (i.e., Equation~\ref{equ:temporal_fp_equ_1}) for our imputation. Next, to solve Equation~\ref{equ:temporal_fp_equ_2}, the crucial step is to calculate the adjacency matrix, i.e., $\mathbf{A}_{\tau}^{n-\mathtt{T}:n+p}$, corresponding to the windowed TNG (i.e., $\mathcal{G}_\tau^{n-\mathtt{T}:n+p}$) in Equation~\ref{equ:temporal_fp_equ_2}. As TNG evolves, $\mathcal{G}_\tau^{n-\mathtt{T}:n+p}$ changes as well. Nevertheless, the adjacency matrix corresponding to $\mathcal{G}_\tau^{n-\mathtt{T}:n+p}$ will keep consistent due to the following property of TNG.}

\begin{property}[Consistency of Adjacency Matrix]\label{prop:adj_consist}
For a window $[n-\mathtt{T}:n+p]$, the adjacency matrix of its TNG is $\mathbf{A}_\tau^{n-\mathtt{T}:n+p}$. 
Sliding the window to the future by a stride $p$ produces a new graph with adjacency matrix $\mathbf{A}_\tau^{n-\mathtt{T}+p:n+2p}$. 
The two matrices are actually the same, i.e., $\mathbf{A}_\tau^{n-\mathtt{T}:n+p} = \mathbf{A}_\tau^{n-\mathtt{T}+p:n+2p}$.
\end{property}

\begin{example}
{In Figure~\ref{fig:tfp_FRAME} (b), with a window of length $\mathtt{T}+p=4$, sliding the window from $n=5$ to $n=6$ with stride $p=1$ reveals that the subgraph structure in the window {remains the same from $n=5$ to $n=6$, despite minor node adding or removing. As a result}, their corresponding adjacent matrices are the same.}
\end{example}

Property~\ref{prop:adj_consist} eliminates the need to constantly update the TNG and recompute the adjacency matrix for data imputation in a window-based mode.
With determined parameters, namely the {retrospect length $\tau$}, the history window length $\mathtt{T}$, and the number of new instances $p$, we can precompute an adjacency matrix and reuse it thereafter. This reduces resource consumption.
The procedure is formalized in Algorithm~\ref{alg:precomp_adj}.
It first initializes an all-zero adjacency matrix of size $(\mathtt{T}+p)\times (\mathtt{T}+p)$ (line~1). 
Then, it connects each instance to its $\tau$ temporal neighbors, i.e., $\tau$ succeeding instances (lines~2--4). 
If the current timestep ($i+\tau$) exceeds the window length $\mathtt{T}$, only instances within the window are considered (line~3).

\begin{algorithm}
\small
\caption{\textsc{Adjacency Matrix Computation}\label{alg:pre_adj} (history window length $\mathtt{T}$, number of new instances $p$, retrospect length $\tau$)} \label{alg:precomp_adj}
\begin{algorithmic}[1]
\State Initialize an all-zero adjacency matrix $\mathbf{A} \in \mathbf{0}^{(\mathtt{T}+p) \times (\mathtt{T}+p)}$
\For {$i = 1, \ldots, \mathtt{T}+p$}
    \For {$j = i+1, \ldots, \min\{i+\tau, \mathtt{T}+p\}$}
        \State $\mathbf{A}_{ij} = 1; \mathbf{A}_{ji} = 1$
    \EndFor
\EndFor
\State \Return $\mathbf{A}$

\end{algorithmic}
\end{algorithm}

\smallskip
\noindent\textbf{Window-based \TFP{} Algorithm}.
Now we are ready to present the window-based \TFP{} (\WTFP{}) in Algorithm~\ref{alg:tfp}.
%
%
Given the new incremental instances $\Delta {X}$ and the cached historical instances of length $\mathtt{T}$, i.e., ${X}_{n-\mathtt{T}:n}$, we combine them into a larger window ${X}_{n-\mathtt{T}:n+p} \in \mathbb{R}^{(\mathtt{T}+p) \times \mathtt{D}}$ (line~1), where $\mathtt{D}$ is the dimensionality of the sensor data instance.
Next, both ${X}_{n-\mathtt{T}:n+p}$ and its derived mask ${M}_{n-\mathtt{T}:n+p}$ enter the two-step iteration \TFP{} procedure (lines~2--4). 
After $\mathtt{L}$ iterations, the imputed data ${X}_{n-\mathtt{T}:n+p}^{(\mathtt{L})}$ is available, and the last $p$ imputed instances, denoted as $\Delta \Tilde{{X}}$, are extracted (line~5). {Last, we update the cached historical instances with ${X}_{n+p-\mathtt{T}:n+p}$ to ensure optimal performance at the next imputation cycle (line~6).}

\begin{algorithm}
\small
\caption{\WTFP{} (incremental instances $\Delta {X} \in \mathbb{R}^{p \times \mathtt{D}}$, $T$ cached instances ${X}_{n-\mathtt{T}:n}\in \mathbb{R}^{\mathtt{T} \times \mathtt{D}}$, adjacency matrix $\Tilde{\mathbf{A}} \in \{0,1\}^{(\mathtt{T}+p) \times (\mathtt{T} +p)}$, number of iterations $\mathtt{L}$)} \label{alg:tfp}
\begin{algorithmic}[1]
\State ${X}_{n-\mathtt{T}:n+p} \gets {X}_{n-\mathtt{T}:n} + \Delta {X}$; obtain mask ${M}_{n-\mathtt{T}:n+p}$ from ${X}_{n-\mathtt{T}:n+p}$
\For {$l = 0, \ldots, \mathtt{L}-1$}
  \State $\Tilde{{X}}_{n-\mathtt{T}:n+p}^{(l+1)} \leftarrow  \Tilde{\mathbf{A}}{X}_{n-\mathtt{T}:n+p}^{(l)}$
  \State ${X}_{n-\mathtt{T}:n+p}^{(l+1)} \leftarrow  {X}_{n-\mathtt{T}:n+p}^{(0)} \odot {M}_{n-\mathtt{T}:n+p} + \Tilde{{X}}_{n-\mathtt{T}:n+p}^{(l+1)} \odot (1 - {M}_{n-\mathtt{T}:n+p})$
\EndFor
\State obtain imputed result $\Delta \Tilde{{X}} \gets {X}_{n-\mathtt{T}:n+p}^{(\mathtt{L})} [-p:]$ 
\State update the cached $\mathtt{T}$ instances in the history window with ${X}_{n+p-\mathtt{T}:n+p}$

\State \Return $\Delta \Tilde{X}$

\end{algorithmic}
\end{algorithm}

\subsection{Complexity Analysis}\label{ssec:complexity}

We present the complexity analysis of \WTFP{} and \NTFP{}.

\smallskip
\noindent\textbf{Space Complexity}.
\WTFP{} in Algorithm~\ref{alg:tfp} stores $\mathtt{T}$ historical data instances and $p$ new instances per processing circle, which requires $(\mathtt{T}+p)\mathtt{D}$ unit space. 
The precomputed adjacency matrix adds $(\mathtt{T}+p)^2$ space, resulting in a total cost of $\mathcal{O}((\mathtt{T}+p)^2 + (\mathtt{T}+p)\mathtt{D}) = \mathcal{O}(1)$, given that $\mathtt{T}$, $p$, and $\mathtt{D}$ are all constants. 

In contrast, \NTFP{} on the entire TNG has a space complexity of $\mathcal{O}((n+p)^2 + (n+p)\mathtt{D}) = \mathcal{O}(n^2)$. 
On the other hand, the state-of-the-art online imputer {Centroid Decomposition (\CD{})}~\cite{khayati2020orbits} has a linear $O(n)$ space complexity for optimal data stream performance.

Overall,
$\mathcal{O}((\mathtt{T}+p)^2 + (\mathtt{T}+p)\mathtt{D}) = \mathcal{O}(1) \ll \mathcal{O}(n) \ll \mathcal{O}(n^2)$.
Thus, our \WTFP{} with the optimum history window achieves constant space complexity, much more efficient than \NTFP{} and \CD{}. 


\smallskip
\noindent\textbf{Time Complexity}.
In each imputation circle, \WTFP{} conducts $\mathtt{L}$ iterations of two-step matrix multiplication, with each iteration involving $\big( (\mathtt{T}+p)^2\mathtt{D} + 2(\mathtt{T}+p)\mathtt{D} \big)$ computations. 
Thus, $\mathtt{L}$ iterations require $\big( (\mathtt{T}+p)^2\mathtt{L}\mathtt{D} + 2(\mathtt{T}+p)\mathtt{L}\mathtt{D} \big)$ computations. Again, as $\mathtt{T}$, $\mathtt{L}$, $\mathtt{D}$, $p$ are all constants, the time complexity is $\mathcal{O}(1)$.  

For \NTFP{}, the computations needed are $\mathcal{O}((n+p)^2\mathtt{L}\mathtt{D} + 2(n+p)\mathtt{L}\mathtt{D})$, which simplifies to $\mathcal{O}(n^2)$. 
Moreover, the mentioned state-of-the-art online imputer \CD{}~\cite{khayati2020orbits} achieves a time complexity of $\mathcal{O}(n)$. 

Overall,
$
\mathcal{O}((\mathtt{T}+p)^2\mathtt{L}\mathtt{D} + 2(\mathtt{T}+p)\mathtt{L}\mathtt{D}) = \mathcal{O}(1) \ll \mathcal{O}(n) \ll \mathcal{O}(n^2)
$.
Thus, \WTFP{} achieves constant time complexity, much more efficient than \CD{}~\cite{khayati2020orbits} or \NTFP{}.


\smallskip
\noindent\textbf{Summary}.
The $\mathcal{O}(1)$ time and space complexities of \WTFP{} make it suitable for low-resource data imputation.


\section{Integrating Window-based \TFP{} with Dynamic retrospect length}\label{sec:dynamic_tfp}

The performance of \WTFP{} depends on the appropriate retrospect length $\tau$, since it is essential for creating the TNG and capturing homophily. This section discusses determining $\tau$ dynamically according to the current data characteristics. 
Section~\ref{ssec:dynamic_tau} analyzes the relationship between the optimal $\tau$ and the data sparsity in a window. Section~\ref{ssec:dynamic_algorithm} introduces a \WTFP{} variant {(i.e., \DTFP{})} that adjusts $\tau$ based on the varied data sparsity across different windows.

\subsection{Determining Proper Retrospect Length $\tau$}
\label{ssec:dynamic_tau}

Intuitively, the value of a proper $\tau$ is related to the data sparsity of a specific window. Higher sparsity requires a longer historical retrospect for adequate imputation information, whereas lower sparsity needs only the nearest neighbors. We start by defining \emph{window sparsity} to measure data sparsity in an extended data window.

\begin{definition}[Window Sparsity] 
The sparsity $r_w$ of a data window is computed as the proportion of missing values to total expected values within a data window:
\begin{equation}\label{equ:win_sparsity}
    r_w = 1 - \frac{Sum({M}_{n-\mathtt{T}:n+p})}{(\mathtt{T}+p)\times \mathtt{D}}
\end{equation}
where $[n-\mathtt{T}:n+p]$ is a window that extends the optimum history window $[n-\mathtt{T}:n]$ by including $p$ immediately newer instances $[n:n+p]$, ${M}_{n-\mathtt{T}:n+p}$ is the mask matrix of the instances in this window, i.e., ${X}_{n-\mathtt{T}:n+p}$, and $Sum(\cdot)$ sums all binary components in the matrix, indicating how many values are observed. Note that $r_w \in [0, 1)$.
\end{definition}

Next, we explore the relationship between the optimal $\tau$ and window sparsity $r_w$. Intuitively, as window sparsity $r_w$ increases, the optimal value of the retrospect length $\tau$ also increases. In sparser data, the nearest neighbor may provide limited information that imputing the targeted instance can refer to, and thus a larger $\tau$ is needed to reach older instances and gather more data for imputation. Conversely, in less sparse data, the closest neighbor instances typically share more homophily and thus offer more relevant information for imputation.

Due to the correlation between the optimal $\tau$ and $r_w$, we simply assume that the optimal $\tau$ increases approximately linearly with $r_w$, i.e., $\tau = k \cdot r_w + b$. When $r_w=0$, $\tau$ is supposed to be $0$ since there is no missing values and no imputation is needed. Therefore, the function relating window sparsity and optimal $\tau$ can be simplified as:
\begin{equation}\label{equ:adapt_tau}
    \tau = k \cdot r_w
\end{equation}
where $0 \leq r_w \leq 1$ and $k$ is the optimal $\tau$ value when $r_w = 1$. Intuitively, $k$ is a constant 
across different datasets, given that no values are observed when $ r_w = 1$ (i.e., 100\% missingness) in a data window, and hence little effect comes from the characteristics of the datasets in determining the value of $k$. Thus, we can derive the value of $k$ by sampling a few instances of $(r_w, \tau)$ from any of the datasets, and the derived $k$ value turns out to be consistent across datasets (to be demonstrated in Section~\ref{sssec:dynamic_tau}). In practice, the value of $k$ is set to $5$ across datasets.

Furthermore, in practice, $r_w$ hardly gets the value of $1$ because it is almost unlikely to see that all values are missed in a data window. Also, $\tau$ must be an integer value as it indicates how many neighbors to be retrospected. Given all these, we apply a floor function to the derived function in Equation~\ref{equ:adapt_tau} to obtain an integer optimal $\tau$ value. Thus, the relationship between optimal $\tau$ and $r_w$ is given by: 
\begin{equation}\label{equ:adapt_tau_bound}
\tau = \max \big(1,  \floor*{k\cdot r_w}\big),   \,\,\,\, 0 < r_w < 1 
\end{equation}
As $\tau = 0$ if $r_w = 0$ as mentioned above, we starts from  $r_w >0$ in Equation~\ref{equ:adapt_tau_bound}.

\subsection{\WTFP{} with Dynamic $\tau$ (\DTFP{})}
\label{ssec:dynamic_algorithm}

{Based on the above analysis, the optimal $\tau$ is determined by window sparsity $r_w$. 
Given that missing values occur randomly and $r_w$ may vary across windows, it is {desirable} to dynamically adjust both the $\tau$ value and the resulting adjacency matrix $\Tilde{\mathbf{A}}$ to achieve {even more} effective imputation results. 
Thus, we propose the window-based temporal feature propagation with dynamic retrospect length $\tau$, denoted as \DTFP{}, as formalized in Algorithm~\ref{alg:dtfp}.}

{The algorithm initially aggregates the $\mathtt{T}$ cached historical instances (${X}_{n-\mathtt{T}:n}$) and the $p$ new instances ($\Delta {X}$) into an extended window, ${X}_{n-\mathtt{T}:n+p}$ (line 1). 
Next, it computes the window sparsity $r_w$ based on the obtained mask matrix ${M}_{n-\mathtt{T}:n+p}$ (line~2). 
If $r_w = 0$, indicating no missing values in this window, imputation is unnecessary (line~3). 
Otherwise, it derives the proper $\tau$ value based on the window sparsity (line~4). 
If the updated $\tau$ matches the current one, the current adjacency matrix is reused (line~5). 
Otherwise, Algorithm~\ref{alg:pre_adj} is invoked to recompute the adjacency matrix $\Tilde{\mathbf{A}}$ (line~6). 
Subsequently, $\Delta {X}$ and the updated adjacency matrix $\Tilde{\mathbf{A}}$ are fed into \WTFP{} (i.e., Algorithm~\ref{alg:tfp}) to obtain the imputed result $\Delta \Tilde{{X}}$ for $\Delta {X}$ (line~7). 
Finally, the cached instances in the history window are updated with ${X}_{n+p-\mathtt{T}:n+p}$, and $\tau_{cur}$ and $\Tilde{\mathbf{A}}_{cur}$ are updated with the present $\tau$ and $\Tilde{\mathbf{A}}$, respectively (lines~8--9).}

\begin{algorithm}
\small
\caption{\DTFP{} (incremental instances $\Delta {X} \in \mathbb{R}^{p \times \mathtt{D}}$, $\mathtt{T}$ cached instances ${X}_{n-\mathtt{T}:n}\in \mathbb{R}^{\mathtt{T} \times \mathtt{D}}$, current $\tau$ value $\tau_{cur}$, current adjacency matrix $\Tilde{\mathbf{A}}_{cur}$, number of iterations $\mathtt{L}$)} \label{alg:dtfp}
\begin{algorithmic}[1]
\State ${X}_{n-\mathtt{T}:n+p} \gets {X}_{n-\mathtt{T}:n} + \Delta {X}$ ; obtain mask ${M}_{n-\mathtt{T}:n+p}$ from ${X}_{n-\mathtt{T}:n+p}$
\State compute window sparsity $r_w$ according to Equation~\ref{equ:win_sparsity} 
\If {$r_w ==  0$}
    \Return
\EndIf
\State $\tau \gets \max \big(1,  \floor*{k\cdot r_w}\big)$ \Comment{update new $\tau$ value using Equation~\ref{equ:adapt_tau_bound}}

\If {$\tau ==  \tau_{cur}$}
    $\Tilde{\mathbf{A}} = \Tilde{\mathbf{A}}_{cur}$
\Else
    {} {recompute adjacency matrix: $\Tilde{\mathbf{A}} \gets$ by Algorithm~\ref{alg:precomp_adj}($\mathtt{T}$, $p$, $\tau$)}
\EndIf

\State $\Delta \Tilde{X} \gets$ Algorithm~\ref{alg:tfp}($\Delta {X}, {X}_{n-\mathtt{T}:n}, \Tilde{\mathbf{A}}, \mathtt{L}$)

\State update the $\mathtt{T}$ cached instances in the history window with ${X}_{n+p-\mathtt{T}:n+p}$

\State update $ \tau_{cur}$ with $\tau$ and $\Tilde{\mathbf{A}}_{cur}$ with $\Tilde{\mathbf{A}}$ 

\State \Return $\Delta \Tilde{X}$



\end{algorithmic}
\end{algorithm}

\noindent\textbf{Complexities of Algorithm~\ref{alg:dtfp} (\DTFP{}).} Both space and time complexities of \DTFP{} remain the same as the counterparts of \WTFP{}, i.e., $\mathcal{O}(1)$. However, dynamic $\tau$ determining incurs a constant extra time cost for \DTFP{}, as to be demonstrated in Section~\ref{sssec:eva_online_impute_efficiency}.

\section{Experimental Studies}
\label{sec:experiments}

\subsection{Overall Settings}

\noindent\textbf{Datasets}.
Following a previous study~\cite{khayati2020orbits}, we use four real datasets.

\begin{itemize}[leftmargin=*]

\item \Motion{}~\cite{malekzadeh2019mobile} dataset comprises human movement data from motion sensors like accelerometers and gyroscopes on smart devices. Attributes include attitude, gravity, user acceleration, etc.

\item \Bafu{}~\cite{waterData}, provided by BAFU, Swiss Federal Office for the Environment, features high-frequency water pressure measurements from Swiss rivers during rainy seasons.
%

\item \Gas{}~\cite{rodriguez2014calibration} contains varying levels of chemical gas concentrations, collected via a smart gas delivery platform at UC San Diego.


\end{itemize}

The key characteristics of the datasets are summarized in Table~\ref{tab:dataset_des}. 
All datasets exhibit high sampling rates as per the previous study~\cite{khayati2020orbits}, e.g., the sampling rate of \Motion{} is as high as 50 Hz.
%
%

\begin{table}[!htbp]
    \centering
    \footnotesize
    \caption{Key characteristics of the datasets.}
    \label{tab:dataset_des}
    \renewcommand{\arraystretch}{0.8}
    \begin{tabular}{l|ccc}
    \toprule
    {Dataset}  & {\Motion{}} & {\Bafu{}}  & {\Gas{}} \\ 
    \midrule
    Dimensionality of Instances  & 20 & 10 & 100  \\
    Length of Data Streams   & 10K &50K & 1K  \\
     Periodic & No &  Yes & No   \\
     Heterogeneous Attributes & Yes& No & No \\
    \bottomrule
    \end{tabular}
\end{table}

    








\noindent\textbf{Baselines}. 
{We compare our proposed \WTFP{} (Section~\ref{ssec:wtfp}) and \DTFP{} (Section~\ref{ssec:dynamic_algorithm})  with {multiple} baseline methods adapted to our resource-constrained setting, as categorized in Table~\ref{tab:baselines}.}
{Traditional and batch-based (time series) imputers are modified to operate in a window-based mode, as handling the entire stream is infeasible due to the infinite stream length, limited memory, and low latency tolerance. 
{We exclude \NTFP{} (Section~\ref{ssec:tfp}) as its quadratic complexities cannot scale and incurs} out-of-memory error as the stream evolves.}

\noindent\textbf{Data Stream Creation}. 
To build data streams with these real datasets, we use Confluent's \texttt{Kafka}~\cite{conf_kafka} to create a \texttt{Kafka} stream. 
More specifically, the \texttt{Kafka} producer takes as input a dataset and writes it into a \texttt{Kafka} topic~\cite{confcloud}. The \texttt{Kafka} consumer running in the Raspberry Pi 5 device reads the data from the topic continuously via network and imputes the data in every window.

\noindent\textbf{Resource-constrained Hardware.} We perform all experiments on a typical edge device, i.e., Raspberry Pi 5 with a 2.4 GHz quad-core ARM Cortex-A76 CPU and 8 GB memory. All code is implemented in Python 3.8 and PyTorch 1.8 (for neural networks).  
The codebase and datasets are available on Github~\cite{codeRepo}.

\noindent\textbf{Parameter Settings}. 
We vary two key parameters of a data stream. First, following previous studies~\cite{khayati2020orbits,li2023missing,du2023saits}, we randomly remove a fraction of observed values in the stream and use them as the ground truth for accuracy evaluation. The removal fraction is called \emph{missing ratio}, which varies in $[10\%, 30\%, \textbf{50}\%, 70\%, 90\%]$---higher missing ratios indicate sparser data streams. Second, at each imputation window, we vary the number of new instances to be imputed, i.e., $p$, in $[5, \textbf{10}, 15, 20, 25]$. For both parameters, the values in bold are default. 
In addition, we set $k$ to 5 across datasets (cf.\ Section~\ref{sssec:dynamic_tau}).
We set the history window length $\mathtt{T}$ to 40, the lower bound of the optimum window (see Lemma~\ref{lemma:bd_value}) for our methods to enhance efficiency. 
For matrix-based or time series imputers, we set the window length to 150 because these models typically entail a longer window to capture the temporal dependencies to ensure their effectiveness while maintaining efficiency.

\begin{table*}[]
\centering
\small
\caption{Baseline methods.}\label{tab:baselines}
\resizebox{\textwidth}{!}{
\renewcommand{\arraystretch}{0.8}
\begin{tabular}{@{}c|cl@{}}
\toprule
Category                                                                      & Method & Description                                                                                                                             \\ \midrule
\multirow{4}{*}{\begin{tabular}[c]{@{}c@{}}Traditional \\ Imputer\end{tabular}}                                                  & \MEAN{}~\cite{meanImputer}   & \MEAN{} imputes the missing values of new data instances using the mean values of all the instances in the current window.                                              \\ 
                                                                              & \KNN{}~\cite{troyanskaya2001missing}    & \KNN{} uses the mean of a new instance's $K$ nearest neighbors found from the window to impute its own missing value.                                       \\ 
                                                                              & \MICE{}~\cite{azur2011multiple}   & Multiple Imputation by Chained Equation iteratively imputes missing values of each dimension through interdependent features.        \\ 
                                                                              & \MF{}~\cite{hastie2009elements}     & Matrix Factorization takes the data stream as a matrix and employs matrix decomposition to impute missing values.           \\ \midrule
\multirow{2}{*}{\begin{tabular}[c]{@{}c@{}}Batch-based \\ Imputer\end{tabular}} & \BRITS{}~\cite{cao2018brits}  & Bi-directional Recurrent Imputation for Time Series take missing values as variables of an RNN and train RNN for imputation.                               \\ 
                                                                              & \SAITS{}~\cite{du2023saits}  & Self-Attention-based Imputation for Time Series adapts a transformer and adopts a joint training mode for imputation. \\ \midrule

\multirow{2}{*}{\begin{tabular}[c]{@{}c@{}}Online \\ Imputer\end{tabular}}                                                  & \CD{}~\cite{khayati2020orbits}    & Centroid Decomposition take the data stream as a matrix and use centroid decomposition to impute missing values.                                           \\ 
                                                                              &  \MPIN{}~\cite{li2023missing}   & Message Propagation Imputation Network imputes the missing values by exploiting homophily via message propagation process.                          
\\ \bottomrule
\end{tabular}
}
\end{table*}

\noindent\textbf{Evaluation Metrics}.
We evaluate data imputation in terms of both effectiveness and efficiency.
For \emph{effectiveness}, we use Mean Absolute Error (MAE), Root Mean Square Error (RMSE), and Mean Relative Error (MRE) to measure imputation accuracy~\cite{khayati2020orbits,li2023missing,du2023saits}.
%
%
For \emph{efficiency}, we evaluate the costs of time, memory, and energy consumption. 
Time cost is the average imputation per stream window, memory cost is the peak consumption across all windows, and energy consumption is the total over all windows since that in each individual window is too small to be measured by the  \texttt{CodeCarbon}~\cite{codecarbon} library used in our experiments. 

\subsection{Evaluation of Online Imputation}
\label{ssec:eva_online_impute}

We first evaluate all imputation methods under the default settings. The results of imputation accuracy and efficiency are given in Table~\ref{tab:overall_perform}, where the \best{best} and \secBest{second-best} results are highlighted. 

\subsubsection{Overall Imputation Accuracy}

Among all tested methods, our proposed \DTFP{} is the best, followed by our \WTFP{} closely. They both employ a temporal neighbor graph and the temporal feature propagation process to utilize the homophily among data instances for imputation. 
In addition, the theoretically optimum window mechanism (Section~\ref{ssec:wtfp}) enables our methods to achieve a global optimum performance on their respective graphs. Moreover, \DTFP{} adopts a dynamic strategy to determine the optimal $\tau$ value for each window, thus achieving the most accurate imputation results.

In contrast, simple imputers like \MEAN{} and \KNN{} cannot capture the dynamic change of values in streams, yielding significantly less accurate results. 
Moreover, \KNN{} performs even worse than \MEAN{} since \KNN{} has to search for K nearest neighbors based on distance, and the existence of missing values can distort distance calculation. 
While other traditional imputers \MICE{} and \MF{} outperform \MEAN{} and \KNN{}, they fall short compared to \WTFP{} and \DTFP{}. 
This highlights the superiority of exploiting homophily for imputation over chained equations or matrix completion.

The batch-based imputers \BRITS{} and \SAITS{} fail to perform well since these transductive learning-based neural network imputers {necessitate batches of entire time series for effective training (i.e., imputation). 
However, given that a sensor data stream is continuous and unbounded, these models are adapted in a window-based imputation mode and only a limited number of short time series are available for their training for imputation, causing a low imputation accuracy.} 
Nevertheless, \SAITS{} shows relative improvement over \BRITS{} due to its more effective self-attention mechanism. 

Among the online imputers, \CD{} unexpectedly performs poorly than some traditional imputers like \MICE{}. As indicated in a previous study~\cite{khayati2020orbits}, \CD{} usually necessitates the whole matrix (i.e., the entire stream) to capture the correlations for imputation. This is however infeasible in a resource-constrained setting because storing the unbounded stream would result in out-of-memory errors and downtime. In our setting, a window mechanism for \CD{} could avoid such problems but it also makes \CD{} ineffective. 
Therefore, even after adaptations, \CD{} remains unsuitable for imputation on resource-constrained environments.  
Another online imputer, \MPIN{}, also exploits the homophily among data instances but underperforms in most cases compared to \WTFP{} and \DTFP{}. 
This is because \MPIN{}, being a transductive learning-based neural network imputer, requires a larger window of training data to ensure an effective training course (i.e., imputation).

Typically, batch-based imputers like \BRITS{} and \SAITS{} and previous online imputers such as \CD{} and \MPIN{}, are designed for servers and cloud-based platforms. 
Their resource-intensive nature makes them ineffective in resource-constrained environments. 
In contrast, both \WTFP{} and \DTFP{} exploit the homophily using temporal feature propagation, requiring only a limited window of data to achieve globally optimal performance. 
This demonstrates the suitability of \WTFP{} and \DTFP{} for online imputation under resource constraints.

\begin{table*}[!h]
\caption{Overall performance comparison (Units: Time in ms; Memory in MB; Energy in Wh).}
\resizebox{\textwidth}{!}{
\label{tab:overall_perform}
\renewcommand{\arraystretch}{0.8}
\begin{tabular}
{c|ccccccccc|ccccccccc}
\toprule
& \multicolumn{9}{c|}{\textbf{Accuracy}}                                                                                                                            & \multicolumn{9}{c}{\textbf{Efficiency}}                                                                                                                                                                                                                                   \\ 
\cmidrule(r){1-1} \cmidrule(lr){2-10}  \cmidrule(r){11-19}
\multirow{1}{*}{Dataset} 
& \multicolumn{3}{c|}{\Motion{}}                                                     & \multicolumn{3}{c|}{\Bafu{}}                                    & \multicolumn{3}{c|}{\Gas{}}                                                     & \multicolumn{3}{c|}{\Motion{}}                                    & \multicolumn{3}{c|}{\Bafu{}}                                                     & \multicolumn{3}{c}{\Gas{}}                                    \\
\cmidrule(r){1-1} \cmidrule(lr){2-10} \cmidrule(l){11-19}

  Metric & \multicolumn{1}{c|}{MAE}  & \multicolumn{1}{c|}{RMSE} & \multicolumn{1}{c|}{MRE} & \multicolumn{1}{c|}{MAE}  & \multicolumn{1}{c|}{RMSE} & \multicolumn{1}{c|}{MRE} & \multicolumn{1}{c|}{MAE}  & \multicolumn{1}{c|}{RMSE} & \multicolumn{1}{c|}{MRE}   & \multicolumn{1}{c|}{Time}    & \multicolumn{1}{c|}{Memo.} & \multicolumn{1}{c|}{Energy}  & \multicolumn{1}{c|}{Time}    & \multicolumn{1}{c|}{Memo.} & \multicolumn{1}{c|}{Energy}    & \multicolumn{1}{c|}{Time}    & \multicolumn{1}{c|}{Memo.} & Energy  \\ 
  
  \midrule
  
\MEAN{}    & \multicolumn{1}{c|}{0.6}  & \multicolumn{1}{c|}{0.66} & \multicolumn{1}{c|}{0.57} & \multicolumn{1}{c|}{0.31} & \multicolumn{1}{c|}{0.38} & \multicolumn{1}{c|}{0.54} & \multicolumn{1}{c|}{0.49} & \multicolumn{1}{c|}{0.59} & \multicolumn{1}{c|}{0.6} 
& \multicolumn{1}{c|}{\best{11.7}}      & \multicolumn{1}{c|}{\best{1.02}} & \multicolumn{1}{c|}{0.208} & \multicolumn{1}{c|}{\best{6.9}}     & \multicolumn{1}{c|}{\best{1.01}} & \multicolumn{1}{c|}{\secBest{0.19}}   & \multicolumn{1}{c|}{\best{8.5}}     & \multicolumn{1}{c|}{\best{1.02}} & 0.204\\ 

\KNN{}     & \multicolumn{1}{c|}{0.74}  & \multicolumn{1}{c|}{0.82} & \multicolumn{1}{c|}{0.7} & \multicolumn{1}{c|}{0.44} & \multicolumn{1}{c|}{0.56}  & \multicolumn{1}{c|}{0.77} & \multicolumn{1}{c|}{0.59} & \multicolumn{1}{c|}{0.74} & \multicolumn{1}{c|}{0.75} & \multicolumn{1}{c|}{31.7}      & \multicolumn{1}{c|}{\secBest{1.1}} & \multicolumn{1}{c|}{\secBest{0.183}}  & \multicolumn{1}{c|}{32.9}     & \multicolumn{1}{c|}{1.1}  & \multicolumn{1}{c|}{\secBest{0.19}}  & \multicolumn{1}{c|}{28.5}      & \multicolumn{1}{c|}{\secBest{1.1}} & \best{0.176} \\ 

\MF{}      & \multicolumn{1}{c|}{0.28} & \multicolumn{1}{c|}{0.4}  & \multicolumn{1}{c|}{0.26}  & \multicolumn{1}{c|}{0.24} & \multicolumn{1}{c|}{0.3}  & \multicolumn{1}{c|}{0.43} & \multicolumn{1}{c|}{0.3}  & \multicolumn{1}{c|}{0.4}  & \multicolumn{1}{c|}{0.34}  & \multicolumn{1}{c|}{10099} & \multicolumn{1}{c|}{2.3} & \multicolumn{1}{c|}{5.89}  & \multicolumn{1}{c|}{5086} & \multicolumn{1}{c|}{1.61} & \multicolumn{1}{c|}{3.04} & \multicolumn{1}{c|}{6083} & \multicolumn{1}{c|}{1.74} & 3.62   \\

\MICE{}    & \multicolumn{1}{c|}{0.21} & \multicolumn{1}{c|}{0.34} & \multicolumn{1}{c|}{0.19} & \multicolumn{1}{c|}{0.1}  & \multicolumn{1}{c|}{0.17} & \multicolumn{1}{c|}{0.16} & \multicolumn{1}{c|}{0.21} & \multicolumn{1}{c|}{0.32} & \multicolumn{1}{c|}{0.23}
& \multicolumn{1}{c|}{967} & \multicolumn{1}{c|}{3.04} & \multicolumn{1}{c|}{0.712}  & \multicolumn{1}{c|}{381} & \multicolumn{1}{c|}{1.71} & \multicolumn{1}{c|}{0.379}  & \multicolumn{1}{c|}{498} & \multicolumn{1}{c|}{1.84} & {0.444} \\ 
\midrule

\BRITS{}   & \multicolumn{1}{c|}{0.38} & \multicolumn{1}{c|}{0.52} & \multicolumn{1}{c|}{0.34} & \multicolumn{1}{c|}{0.28} & \multicolumn{1}{c|}{0.38} & \multicolumn{1}{c|}{0.52}  & \multicolumn{1}{c|}{0.41} & \multicolumn{1}{c|}{0.53} & \multicolumn{1}{c|}{0.48}
& \multicolumn{1}{c|}{101330} & \multicolumn{1}{c|}{3.23} & \multicolumn{1}{c|}{57.73}   & \multicolumn{1}{c|}{106611} & \multicolumn{1}{c|}{3.11} & \multicolumn{1}{c|}{60.73}  & \multicolumn{1}{c|}{103405} & \multicolumn{1}{c|}{3.13} & {58.91}  \\ 

\SAITS{}   & \multicolumn{1}{c|}{0.2} & \multicolumn{1}{c|}{0.3}  & \multicolumn{1}{c|}{0.18} & \multicolumn{1}{c|}{0.11} & \multicolumn{1}{c|}{0.15} & \multicolumn{1}{c|}{0.21} & \multicolumn{1}{c|}{0.17} & \multicolumn{1}{c|}{0.24} & \multicolumn{1}{c|}{0.21}
& \multicolumn{1}{c|}{25375}   & \multicolumn{1}{c|}{49.42} & \multicolumn{1}{c|}{14.6}   & \multicolumn{1}{c|}{22321} & \multicolumn{1}{c|}{49.32} & \multicolumn{1}{c|}{12.9}    & \multicolumn{1}{c|}{24565} & \multicolumn{1}{c|}{49.34} & {14.18} \\ 
\midrule

\CD{}      & \multicolumn{1}{c|}{0.34} & \multicolumn{1}{c|}{0.53}  & \multicolumn{1}{c|}{0.31}  & \multicolumn{1}{c|}{0.21} & \multicolumn{1}{c|}{0.31} & \multicolumn{1}{c|}{0.41} & \multicolumn{1}{c|}{0.33} & \multicolumn{1}{c|}{0.49} & \multicolumn{1}{c|}{0.39}
& \multicolumn{1}{c|}{41702} & \multicolumn{1}{c|}{2.14} & \multicolumn{1}{c|}{23.85}   & \multicolumn{1}{c|}{18699} & \multicolumn{1}{c|}{1.57} & \multicolumn{1}{c|}{10.78}   & \multicolumn{1}{c|}{23373} & \multicolumn{1}{c|}{1.68} & {13.43}  \\

\MPIN{}    & \multicolumn{1}{c|}{0.21} & \multicolumn{1}{c|}{0.33} & \multicolumn{1}{c|}{0.2}  & \multicolumn{1}{c|}{0.09} & \multicolumn{1}{c|}{0.15} & \multicolumn{1}{c|}{0.16} & \multicolumn{1}{c|}{\secBest{0.14}} & \multicolumn{1}{c|}{\best{0.21}} & \multicolumn{1}{c|}{\secBest{0.16}}
& \multicolumn{1}{c|}{4649} & \multicolumn{1}{c|}{1.49} & \multicolumn{1}{c|}{3.53}  & \multicolumn{1}{c|}{4232} & \multicolumn{1}{c|}{1.39} & \multicolumn{1}{c|}{3.22}  & \multicolumn{1}{c|}{4699} & \multicolumn{1}{c|}{1.4} & {3.56}  \\ 

\WTFP{}     & \multicolumn{1}{c|}{\secBest{0.17}} & \multicolumn{1}{c|}{\secBest{0.25}} & \multicolumn{1}{c|}{\secBest{0.16}} & \multicolumn{1}{c|}{\secBest{0.05}} & \multicolumn{1}{c|}{\secBest{0.08}} & \multicolumn{1}{c|}{\secBest{0.09}} & \multicolumn{1}{c|}{{0.16}} & \multicolumn{1}{c|}{{0.24}} & \multicolumn{1}{c|}{{0.19}}
& \multicolumn{1}{c|}{\secBest{21.2}}      & \multicolumn{1}{c|}{1.12} & \multicolumn{1}{c|}{\best{0.172}}  & \multicolumn{1}{c|}{\secBest{19.2}}      & \multicolumn{1}{c|}{1.11} & \multicolumn{1}{c|}{\best{0.171}}    & \multicolumn{1}{c|}{\secBest{20.5}}      & \multicolumn{1}{c|}{1.12} & \secBest{0.177} \\ 

\DTFP{}    & \multicolumn{1}{c|}{\best{0.14}} & \multicolumn{1}{c|}{\best{0.22}} & \multicolumn{1}{c|}{\best{0.13}} & \multicolumn{1}{c|}{\best{0.04}} & \multicolumn{1}{c|}{\best{0.07}} & \multicolumn{1}{c|}{\best{0.07}} & \multicolumn{1}{c|}{\best{0.13}} & \multicolumn{1}{c|}{\secBest{0.22}} & \multicolumn{1}{c|}{\best{0.15}}

& \multicolumn{1}{c|}{37.7}      & \multicolumn{1}{c|}{\secBest{1.1}} & \multicolumn{1}{c|}{0.19} & \multicolumn{1}{c|}{36.5}      & \multicolumn{1}{c|}{\secBest{1.09}} & \multicolumn{1}{c|}{\secBest{0.19}}  & \multicolumn{1}{c|}{36.4}      & \multicolumn{1}{c|}{\secBest{1.1}} & 0.186 \\ \bottomrule
\end{tabular} 
}

\end{table*}

\subsubsection{Overall Imputation Efficiency}
\label{sssec:eva_online_impute_efficiency}

The efficiency results are also shown in Table~\ref{tab:overall_perform}. 
Overall, \MEAN{}, \KNN{}, \WTFP{}, and \DTFP{} have close efficiency performance and are among the most efficient methods due to their simple design and operation. In contrast, \MF{}, \MICE{}, \BRITS{}, \SAITS{}, \CD{}, and \MPIN{} feature more complicated designs and require more expensive operations, such as matrix completion or backward propagation. In particular, the time and energy costs of \MEAN{}, \KNN{}, \WTFP{}, and \DTFP{} are at least one order of magnitude lower than those of \MF{}, \MICE{}, \BRITS{}, \SAITS{}, \CD{}, and \MPIN{}. 



Specifically, \MICE{} and \MF{} are less time- and energy-efficient than our proposals, given that both chained equation and matrix completion need much more iterations than temporal feature propagation before reaching convergence. Moreover, \MF{} is worse than \MICE{} since \MF{}'s matrix completion is harder to converge than \MICE{}'s chained equations. 

Next, the batch-based imputers \BRITS{} and \SAITS{} incur considerably longer time and more energy than \WTFP{} and \DTFP{}, given that they need to train their models via iterative forward and backward propagations. 
The training process becomes even slower under a resource-constrained environment with limited memory.
Though more efficient than \BRITS{} on imputing a window, \SAITS{} needs more than twenty seconds, unacceptable for high-speed streams like \Motion{} in which a window only lasts for 200 milliseconds.

Moreover, though both \CD{} and \MPIN{} target online data imputation for streams, they are originally designed for a resource-rich environment with powerful CPU or GPU resources. When adapted to resource-constrained Raspberry Pi, they become substantially less efficient---their time and energy costs are orders of magnitude higher than our lightweight \WTFP{} and \DTFP{}.

Between \WTFP{} and \DTFP{}, \WTFP{} consumes less time due to the strategy of precomputing the adjacency matrix (see Property~\ref{prop:adj_consist}) whereas \DTFP{} has to dynamically update its adjacency matrix in case the window sparsity changes (see Algorithm~\ref{alg:dtfp}). However, this dynamic strategy makes \DTFP{} more accurate in imputation.

Regarding memory consumption, imputers such as \KNN{}, \MEAN{}, \WTFP{} and \DTFP{} consume the least memory as they need less data to conduct imputation and have no intermediate status or variables to be kept in memory. In contrast, \BRITS{} and \SAITS{} consume more memory as they are based on sequential neural networks, which themselves need considerable memory. Notably, \SAITS{} consumes the most memory for its complicated transformer structure. 




\subsubsection{Effect of Data Stream Characteristics}
In this part of the experiments, we compare our proposals only with the best competitor method out of each category (cf. Table~\ref{tab:overall_perform}), i.e., \MICE{}, \SAITS{} and \MPIN{}. For imputation accuracy, we focus on RMSE as it is a representative accuracy metric~\cite{khayati2020orbits}. For imputation efficiency, we focus on time cost since a high correlation exists between time and energy costs. It is also noteworthy that memory consumption is usually as stable as that in the default settings (cf. Table~\ref{tab:overall_perform}), as long as the time window does not change in imputation. 
Meanwhile, we only report the experimental results on \Motion{} and \Bafu{} as these two datasets together exhibit sufficient data characteristics.

\begin{figure}[!ht]
\centering
\begin{minipage}[t]{0.234\textwidth}
\centering
\includegraphics[width=\textwidth]{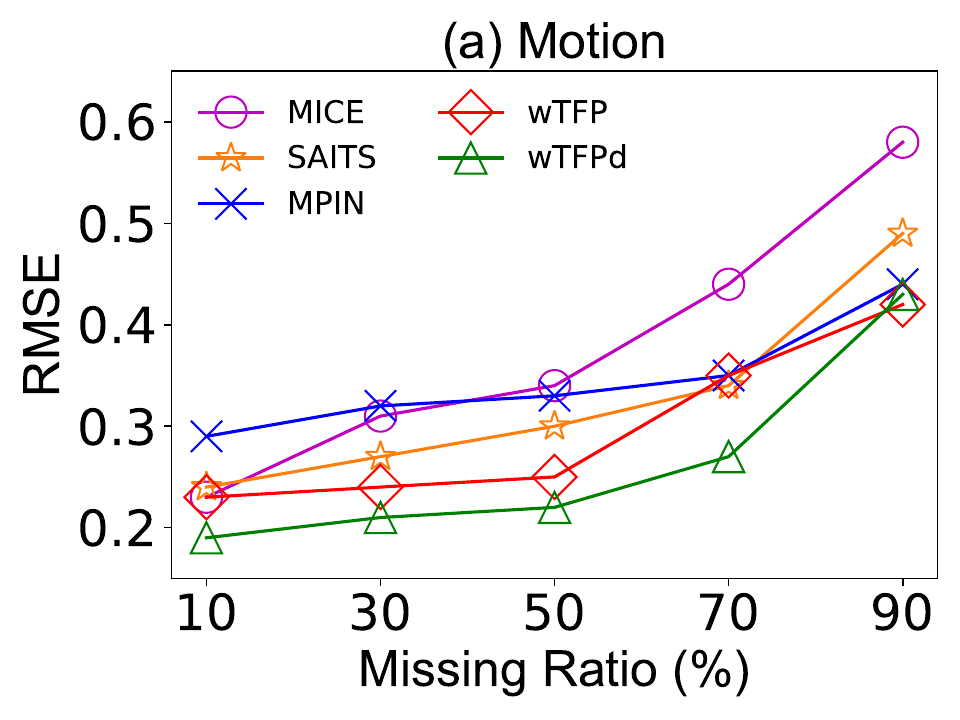}
\end{minipage}
\begin{minipage}[t]{0.234\textwidth}
\centering
\includegraphics[width=\textwidth]{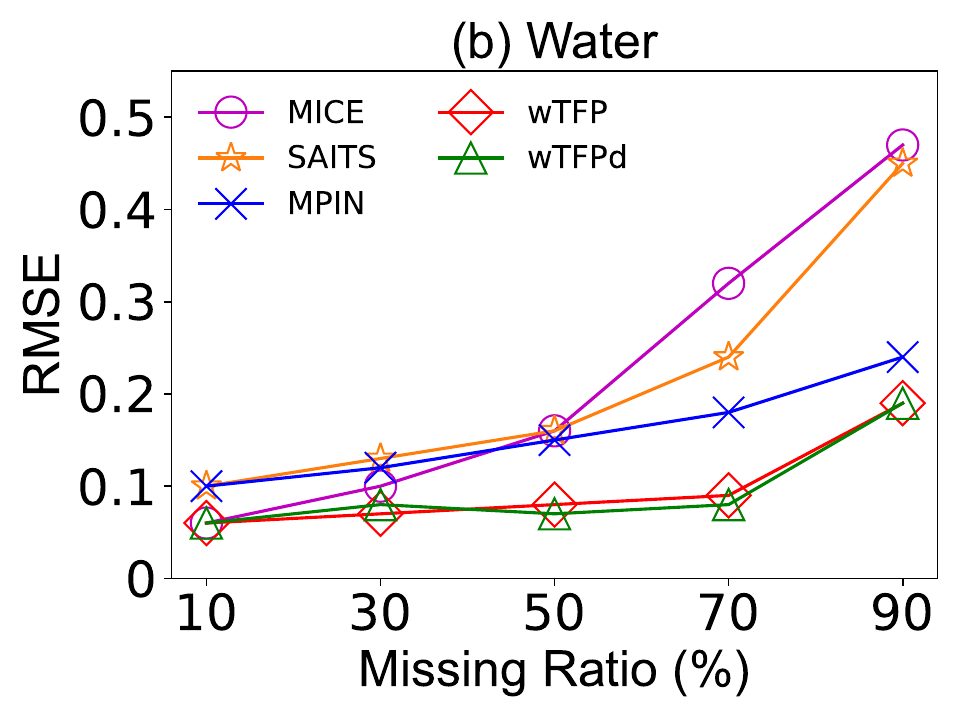}
\end{minipage}
\begin{minipage}[t]{0.234\textwidth}
\centering
\includegraphics[width=\textwidth]{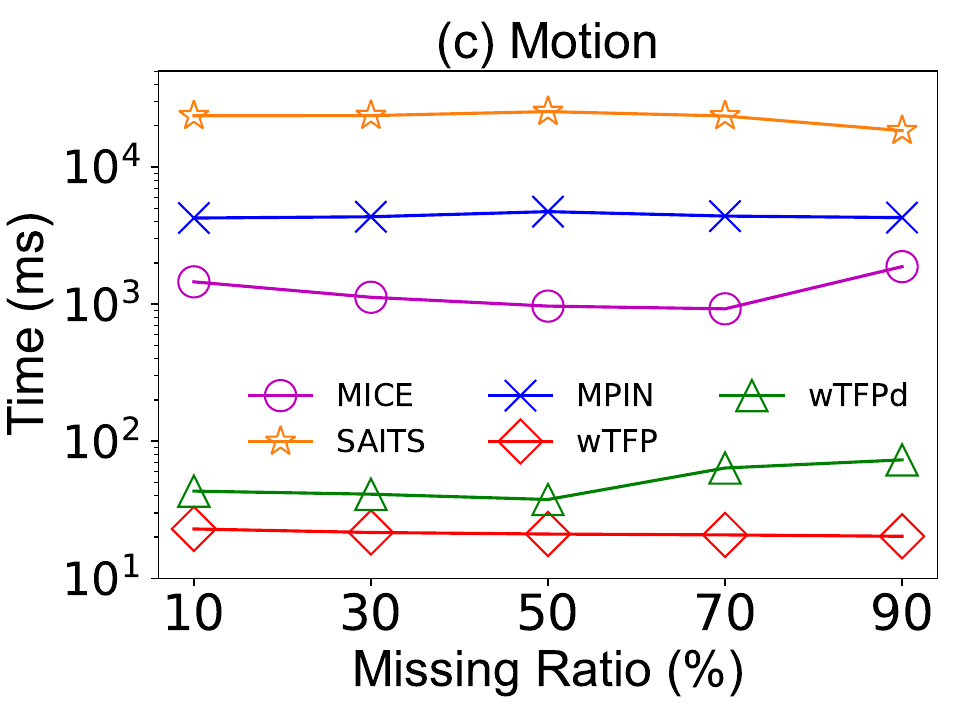}
\end{minipage}
\begin{minipage}[t]{0.234\textwidth}
\centering
\includegraphics[width=\textwidth]{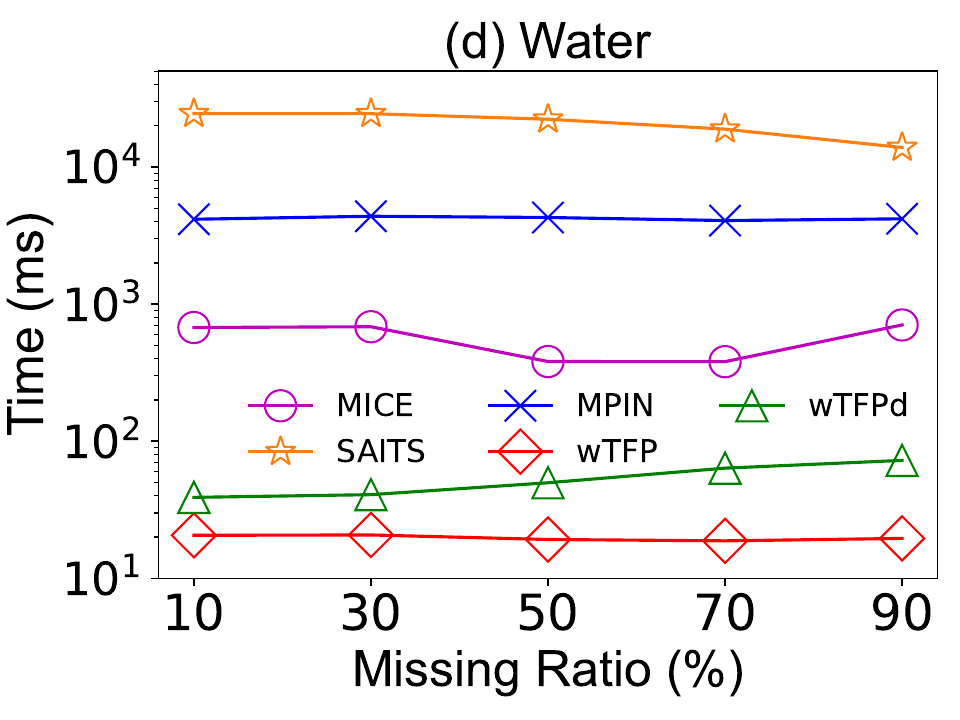}
\end{minipage}

\caption{Effect of missing ratio.}
\label{fig:impu_vary_miss_ratio}
\end{figure}

\noindent\textbf{Effect of Missing Ratio}. We vary the missing ratio to change the data sparsity levels. The effect results are shown in Figure~\ref{fig:impu_vary_miss_ratio}.

Referring to Figures~\ref{fig:impu_vary_miss_ratio} (a) and (b), as the missing ratio (and thus data sparsity) increases, the imputation accuracy of all methods decreases. The higher the sparsity, the fewer the available observed values to be used by the methods for imputing missing values. Hence the imputation accuracy decreases. 
However, the methods that exploit homophily (namely \MPIN{}, \WTFP{}, and \DTFP{}) are more robust to the increase of sparsity, and \WTFP{} and \DTFP{} consistently outperform the others in this course. 
In contrast, \SAITS{} and \MICE{} go through a sharp decrease in accuracy when the data sparsity exceeds 50\%. We attribute this to the benefits of exploiting homophily to recover missing values, as indicated in a previous study~\cite{rossi2022unreasonable}.
Meanwhile, \MICE{}'s imputation error becomes extremely high when the sparsity is up to 90\%. We find out this is because the imputation error is extremely high for some particular values in the data. Thus, \MICE{} is not suitable for highly sparse data as it can produce abnormal imputation results.

Regarding imputation efficiency under varied sparsity levels in Figures~\ref{fig:impu_vary_miss_ratio} (c) and (d), \WTFP{} and \DTFP{} incur much lower time costs than the others. 
Both \WTFP{} and \DTFP{} are lightweight imputers that only involve a few steps of matrix multiplications, whereas \MICE{}, \MPIN{}, and \SAITS{} involve much more complicated computations that incur much higher time costs. 
Moreover, limited memory and CPU resources in the Raspberry Pi device cause \MICE{}, \MPIN{}, and \SAITS{} to incur more time costs compared to their original working in resource-rich environments.
For instance, \SAITS{} needs a few seconds to finish imputation in a resource-rich server~\cite{li2023missing,du2023saits}, but here its time costs are tens of seconds, making it the least efficient method. This indicates the necessity of using a lightweight imputation method in resource-constrained edge devices. Last, \MPIN{} is usually more efficient than \SAITS{} since \MPIN{} is a graph-based model that can conduct imputation in multiple graph nodes (i.e., {data} instances) in parallel~\cite{li2023missing}.

Overall, \WTFP{} and \DTFP{} are the best in terms of both imputation accuracy and efficiency when data sparsity varies. Compared with \WTFP{}, \DTFP{} is even more accurate due to its dynamic $\tau$ strategy which however necessitates dynamic updating of the adjacency matrix and causes \DTFP{} to incur more time cost.

\smallskip

\begin{figure}[!ht]
\centering
\begin{minipage}[t]{0.234\textwidth}
\centering
\includegraphics[width=\textwidth]{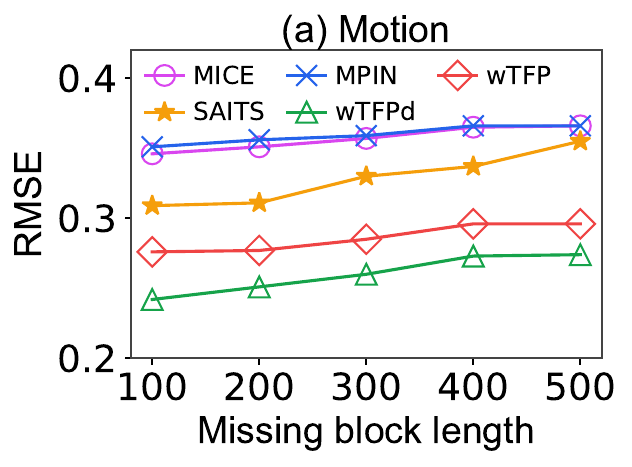}
\end{minipage}
\begin{minipage}[t]{0.234\textwidth}
\centering
\includegraphics[width=\textwidth]{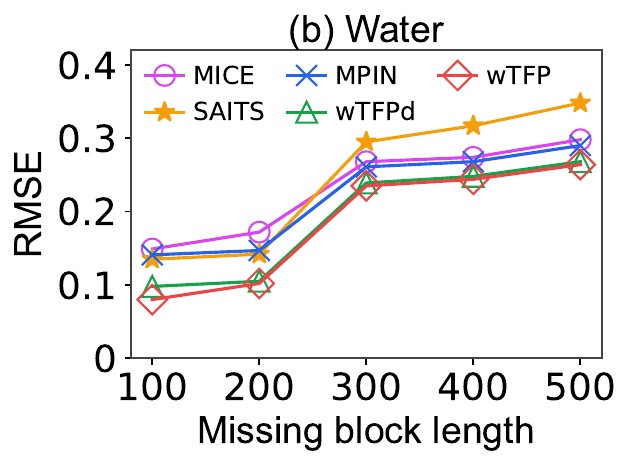}
\end{minipage}
\begin{minipage}[t]{0.234\textwidth}
\centering
\includegraphics[width=\textwidth]{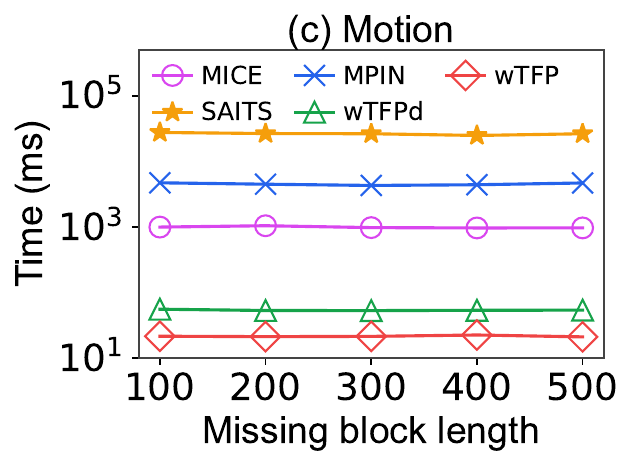}
\end{minipage}
\begin{minipage}[t]{0.234\textwidth}
\centering
\includegraphics[width=\textwidth]{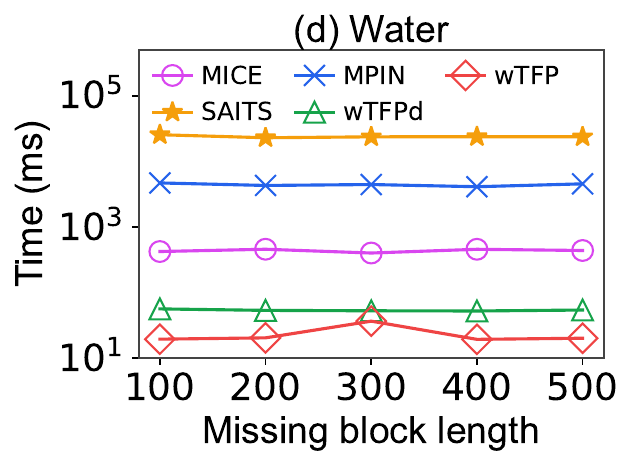}
\end{minipage}
\caption{Effect of Missing Block.}
\label{fig:effect_of_missing_block}
\end{figure}

\noindent\textbf{Effect of Missing Blocks.} Sometimes consecutive data instances may all miss values on the same dimension, forming missing blocks. This set of experiments evaluates the effect of the length of such missing blocks. A missing block covering a certain time length is randomly placed in each dimension of the testing data stream, while other settings follow the default. The average accuracy and efficiency of imputation over the missing blocks are shown in Figure~\ref{fig:effect_of_missing_block}. Referring to Figure~\ref{fig:effect_of_missing_block} (a) and (b), as the length of missing blocks increases, the accuracy of imputation decreases. This is because a longer missing block is usually harder to impute than a shorter missing block. Also, our proposed imputation methods (i.e., \DTFP{} and \WTFP{}) achieve higher accuracy than the baselines across varying lengths of missing blocks. Moreover, $\DTFP{}$ outperforms $\WTFP{}$ in most of the test cases, due to its adaptive $\tau$ decision strategy.

\begin{figure}[!ht]
\centering
\begin{minipage}[t]{0.234\textwidth}
\centering
\includegraphics[width=\textwidth]{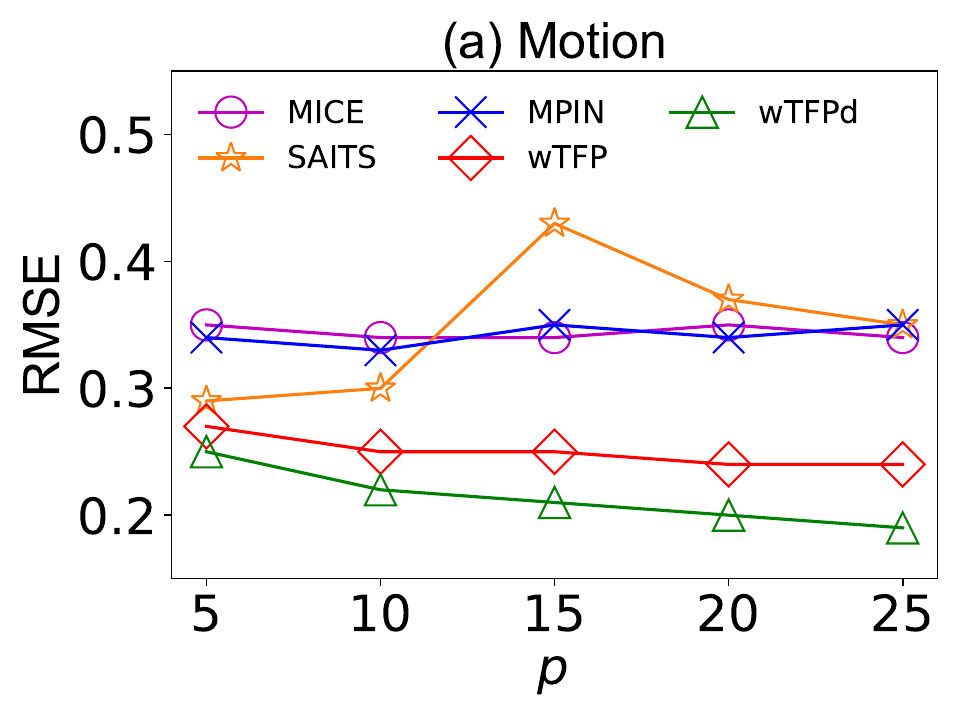}
\end{minipage}
\begin{minipage}[t]{0.234\textwidth}
\centering
\includegraphics[width=\textwidth]{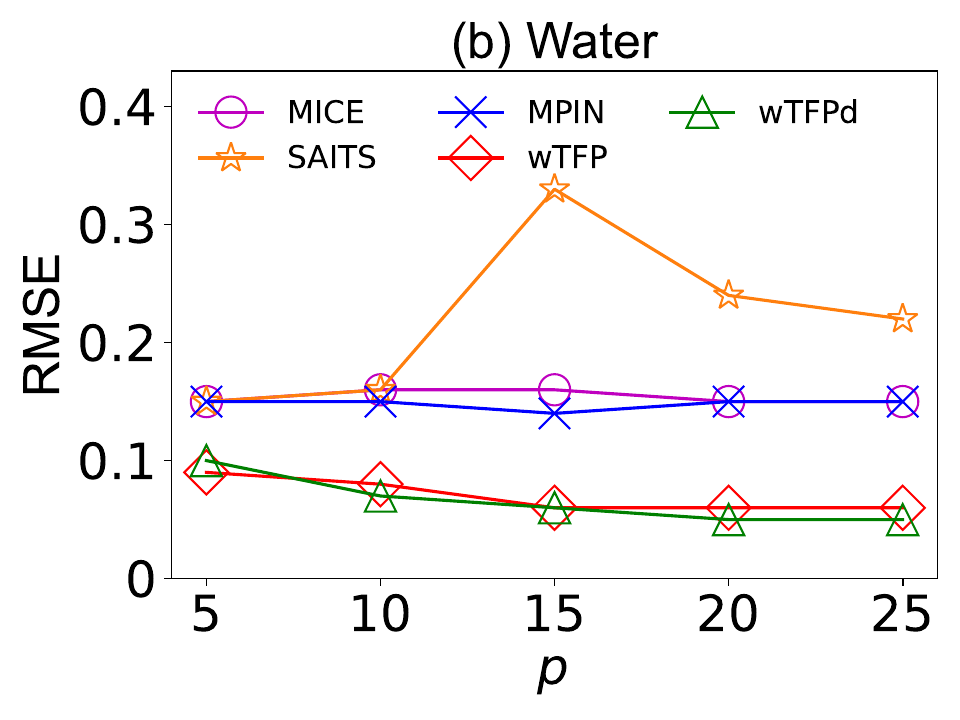}
\end{minipage}
\begin{minipage}[t]{0.234\textwidth}
\centering
\includegraphics[width=\textwidth]{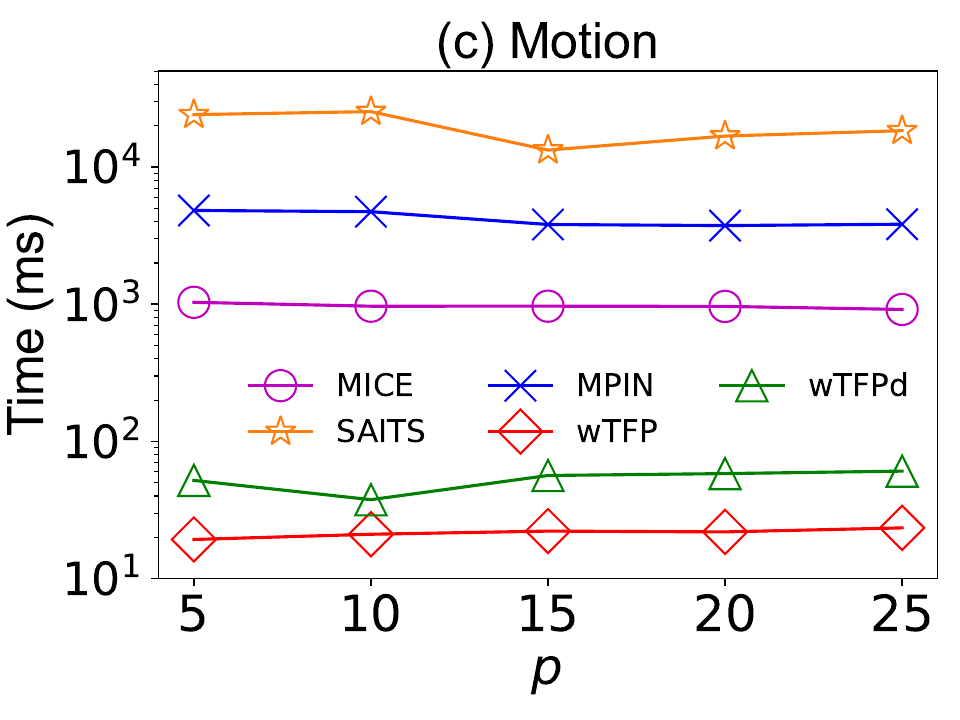}
\end{minipage}
\begin{minipage}[t]{0.234\textwidth}
\centering
\includegraphics[width=\textwidth]{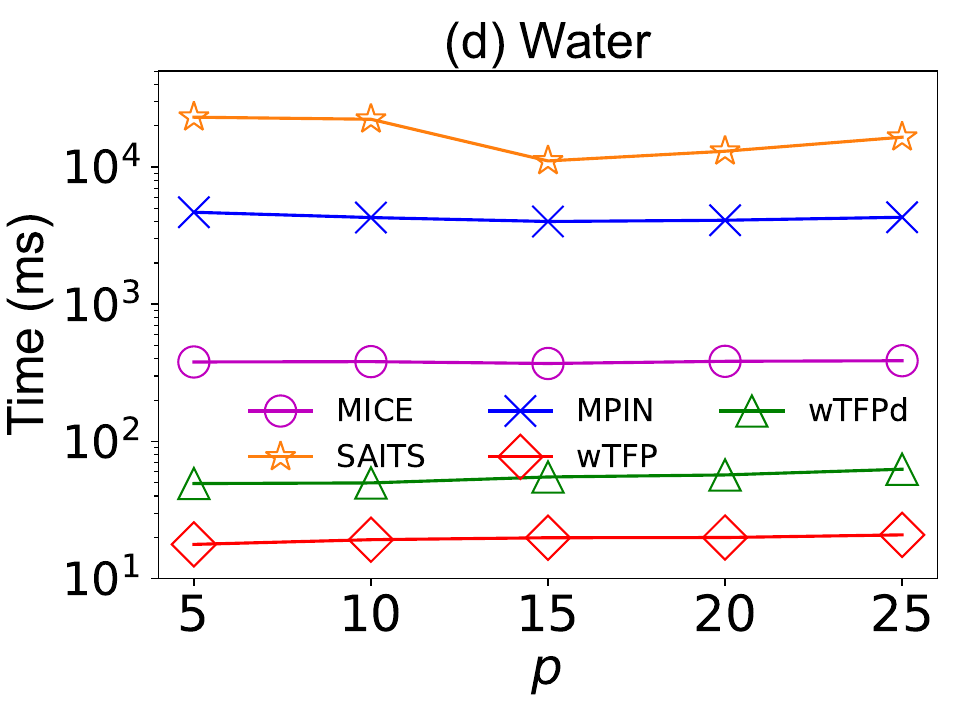}
\end{minipage}
\caption{Effect of $p$.}
\label{fig:effect_of_m}
\end{figure}

Referring to Figures~\ref{fig:effect_of_missing_block} (c) and (d), the imputation time costs are almost the same regardless of the length of missing blocks because the length of missing blocks does not influence the computations for imputations per data window. This is also consistent with the conclusions obtained from Figure~\ref{fig:impu_vary_miss_ratio} and Figure~\ref{fig:effect_of_m}. However, our two imputation methods show orders of magnitude higher efficiency than baselines due to their lightweight designs. Also, $\DTFP{}$ has a slightly higher time cost than $\WTFP{}$ since its dynamic $\tau$ strategy may incur additional overhead.

\smallskip
\noindent\textbf{Effect of New Data Instances}.
We vary the number $p$ of new data instances to impute per window. 
The results are shown in Figure~\ref{fig:effect_of_m}.

As shown in Figures~\ref{fig:effect_of_m} (a) and (b), both \WTFP{} and \DTFP{} can gain accuracy increase with the increase of $p$, and \DTFP{} benefits more from this. A larger $p$ means more data instances in a window can be utilized for exploiting the homophily, which helps achieve higher imputation accuracy.
In contrast, both \MPIN{} and \MICE{} show stable performance as $p$ changes. For \MPIN{}, slightly more data instances in a window barely help it exploit the homophily through training. 
For \MICE{}, it is a dimension-oriented imputation method and thus is more sensitive to the increase of the dimensionality than to the data instances. 
%
{In contrast, \SAITS{}'s imputation accuracy fluctuates with the increase of $p$. We attribute the fluctuations to random factors such as the initialization of {\SAITS{}}, 
given that sequential neural network-based imputers are more sensitive to random initialization than the other methods~\cite{li2023missing}. However, in general, a larger $p$ decreases imputation accuracy for \SAITS{}. This is because a larger $p$ means \SAITS{} needs to capture longer temporal dependencies which is more challenging with limited data.}

According to Figures~\ref{fig:effect_of_m} (c) and (d), the time cost of each imputation method appears stable with the increase of $p$. The new data instances only occupy a small portion of all instances in a window, and thus new instances incur slightly additional time costs. It is noteworthy that the time costs of our proposals are always much lower than that of other methods. Moreover, \WTFP{} is more efficient as it does not need to update the adjacency matrix frequently.

\smallskip

\subsection{Verification of Key Design Components}\label{ssec:eva_component}

\subsubsection{Effect of Graph Types}

\begin{figure}[!ht]
\centering
\begin{minipage}[t]{0.234\textwidth}
\centering
\includegraphics[width=\textwidth]{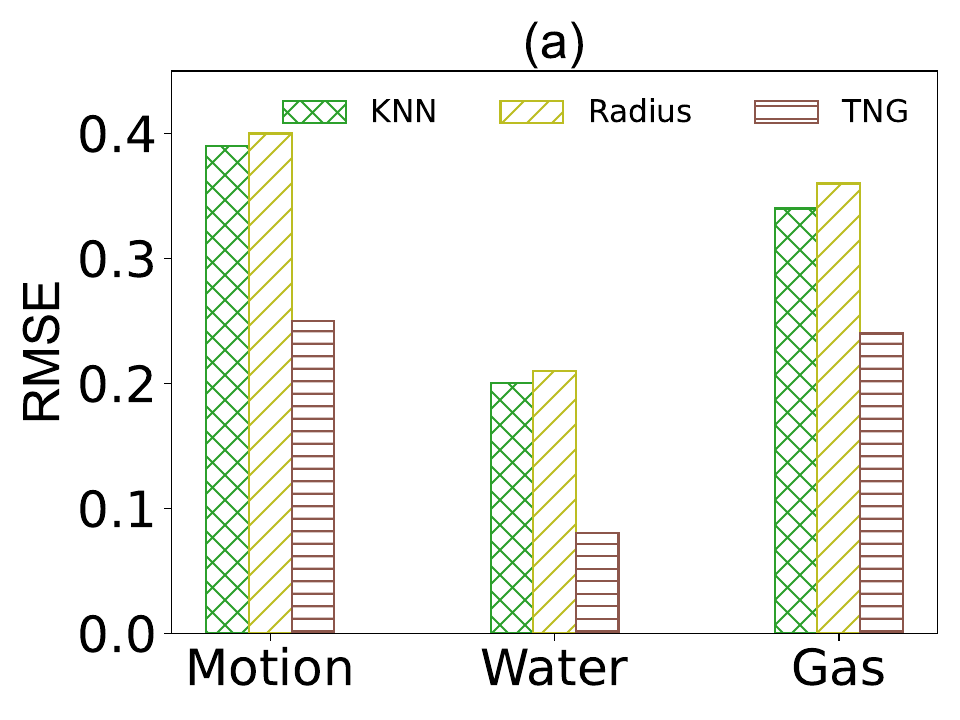}
\end{minipage}
\begin{minipage}[t]{0.234\textwidth}
\centering
\includegraphics[width=\textwidth]{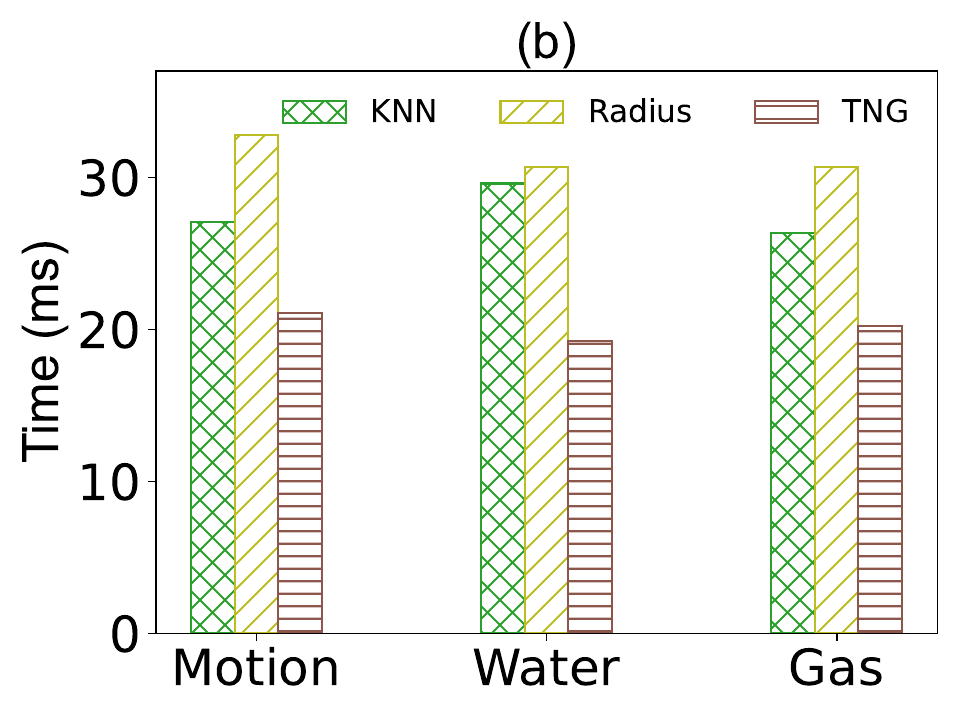}
\end{minipage}
\caption{Effect of graph types.}
\label{fig:type_of_graph}
\end{figure}

As described in Section~\ref{ssec:tem_neighbor_graph}, our \WTFP{} uses a temporal neighbor graph (TNG) to connect data instances. TNG is a key design that serves as a basis for temporal feature propagation.
In this section, we compare our TNG with two alternative graph types. 
{The KNN-based graph~\cite{zhu2003semi} connects each instance with its $K$ nearest neighbors, i.e., $K$ closest instances, based on a distance metric (e.g., Euclidean distance or Cosine distance), whereas the radius-based graph uses a radius as the threshold to include those nearby instances as the neighbor nodes.}
The comparative results under the default settings are shown in Figure~\ref{fig:type_of_graph}. {Note that these two alternative methods have been configured optimally.}
%

Referring to Figure~\ref{fig:type_of_graph} (a), our TNG results in the lowest imputation errors among all graph types. A KNN-based graph or radius-based graph is based on distances to build connections among data instances, while the distance calculation may be inaccurate due to the existence of missing values. Consequently, a KNN- or radius-based graph may be non-homophilic. 
In contrast, our TNG is based on temporal proximity and thus not affected by missing values. 

Next, referring to Figure~\ref{fig:type_of_graph} (b), TNG incurs the lowest time cost among all graph types. A KNN-based graph or a radius-based graph necessitates a recalculation of distance once the data instances change, while our TNG only needs to keep a precomputed adjacency matrix for the whole stream, avoiding the cost of recalculation.



\subsubsection{Existence of Optimum Window Length}\label{sssec:opt_window}
Section~\ref{ssec:wtfp} theoretically derives the existence of an optimum window length $\mathtt{T}$ through Lemmas~\ref{lemma:bd_existence} and~\ref{lemma:bd_value}. Such a $\mathtt{T}$ enables our \WTFP{} and \DTFP{} to have constant time and space complexities in achieving optimal performance of online imputation. Here we empirically show the existence of $\mathtt{T}$ and its effect on \WTFP{}, as the mechanism is the same on \DTFP{}.
%
We set the missing ratio to 0.95 since a higher missing ratio leading to a larger window can account for lower-sparsity cases. Meanwhile, we vary the window length from 0 to 300 and set the number of iterations to 100 to ensure that \WTFP{} can reach full convergence.

\begin{figure}[!ht]
\centering
\begin{minipage}[t]{0.234\textwidth}
\centering
\includegraphics[width=\textwidth]{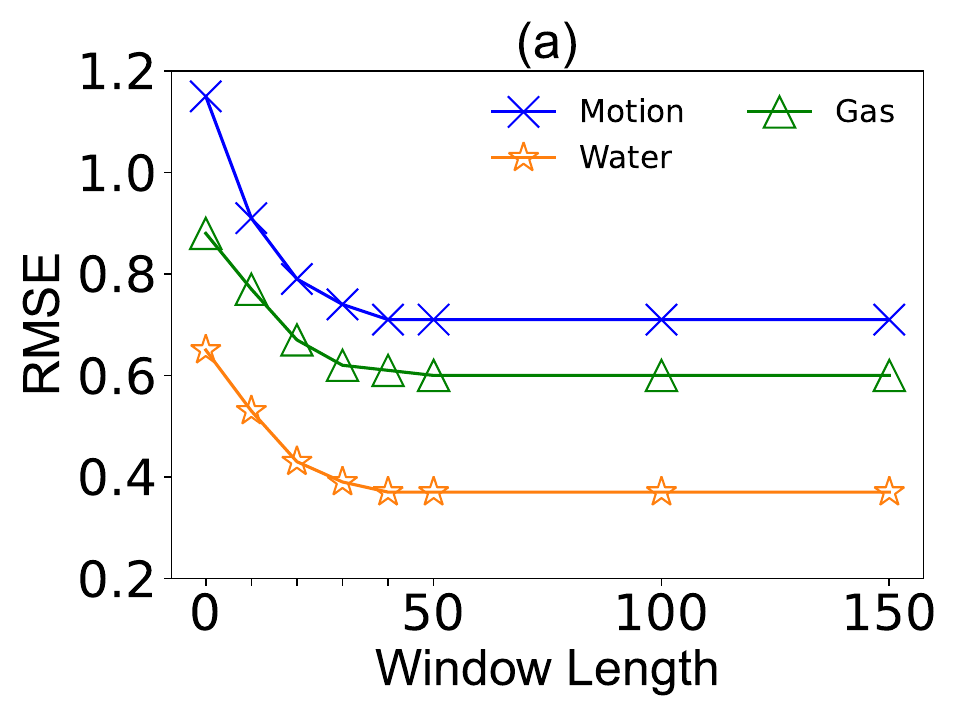}
\end{minipage}
\begin{minipage}[t]{0.234\textwidth}
\centering
\includegraphics[width=\textwidth]{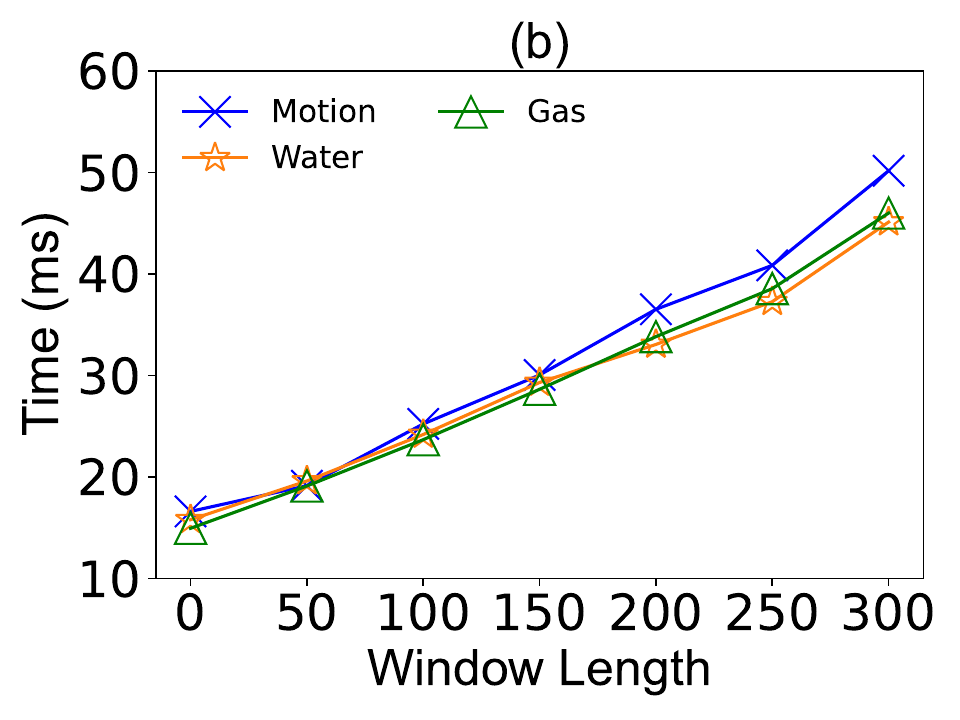}
\end{minipage}
\begin{minipage}[t]{0.234\textwidth}
\centering
\includegraphics[width=\textwidth]{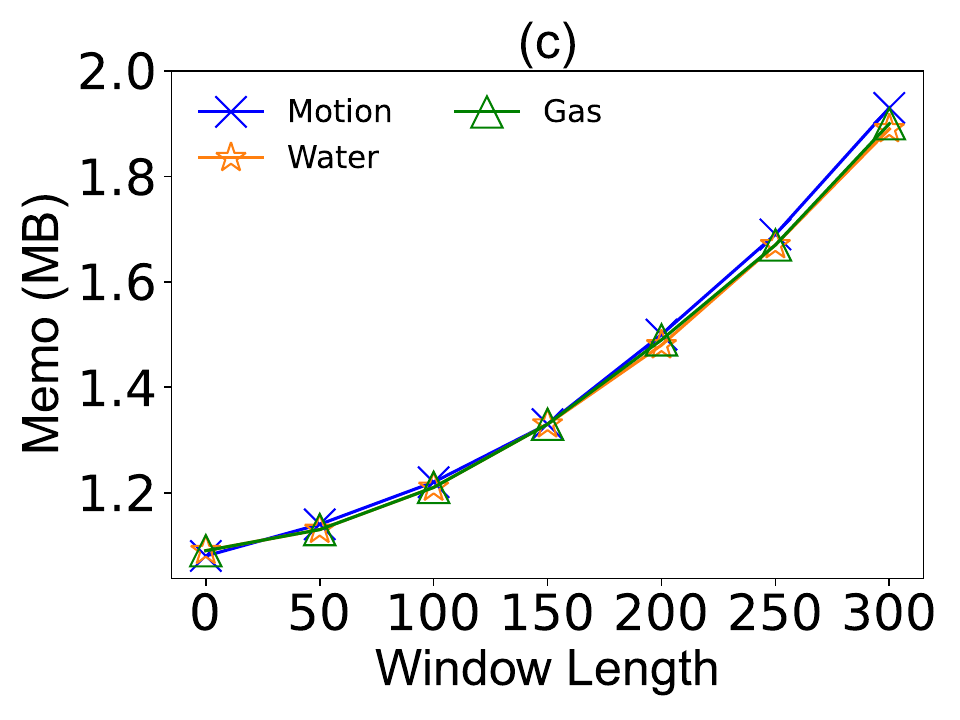}
\end{minipage}
\begin{minipage}[t]{0.234\textwidth}
\centering
\includegraphics[width=\textwidth]{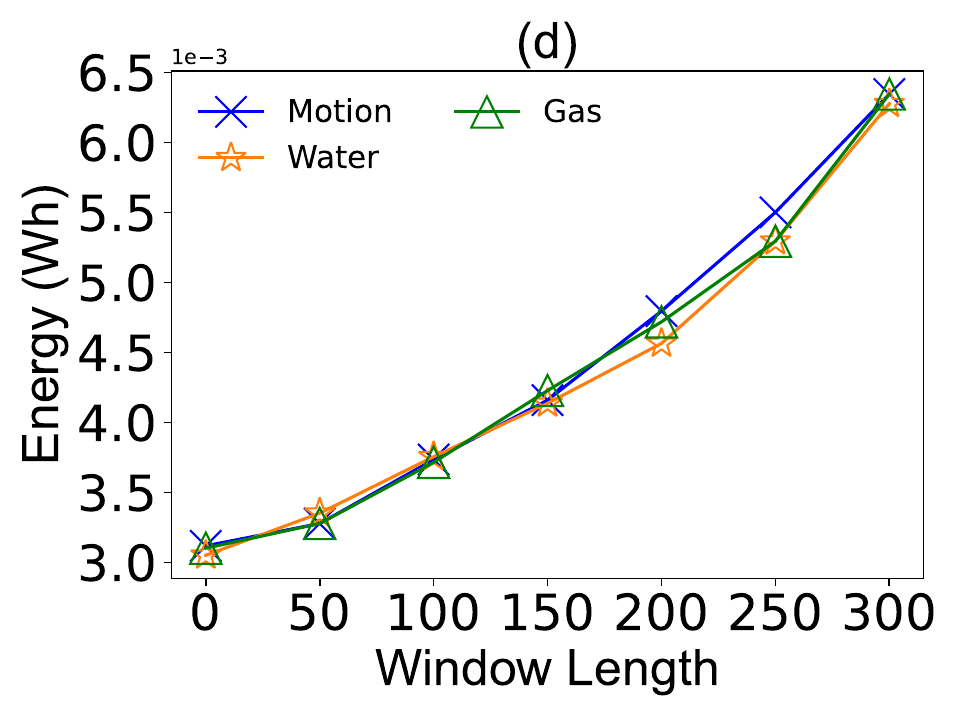}
\end{minipage}

\caption{Verification of the optimum window.}
\label{fig:light_bafu}
\end{figure}

%


Figure~\ref{fig:light_bafu}~(a) reports the results of RMSE. For readability, we only include the window length range from 0 to 150, as a full convergence is already reached much earlier than 150. 
Specifically, as the window length increases from 0 to 40, the imputation error (i.e., RMSE) decreases significantly. This shows that a window reusing part of the history stream can help \WTFP{} (and \DTFP{}) improve imputation accuracy. However, when the window length further increases from 40, the RMSE stops decreasing.
At the same time, the increased window length brings about higher time, space, and energy costs, as shown in Figures~\ref{fig:light_bafu} (b), (c), and (d). These results demonstrate that the optimum window exists and its value is around 40. 
These observations are consistent with our Lemmas~\ref{lemma:bd_existence} and~\ref{lemma:bd_value}. 
Moreover, windows longer than the optimum $\mathtt{T}$ will not improve the imputation accuracy but incur additional costs.
The optimum window mechanism makes both \WTFP{} and \DTFP{} lightweight.

\subsubsection{Effect of Dynamic $\tau$}\label{sssec:dynamic_tau}
In this section, we experimentally verify the dynamic $\tau$ strategy (Section~\ref{ssec:dynamic_tau}) employed in \DTFP{}.

\begin{figure}[!ht]
\centering
\begin{minipage}[t]{0.234\textwidth}
\centering
\includegraphics[width=\textwidth]{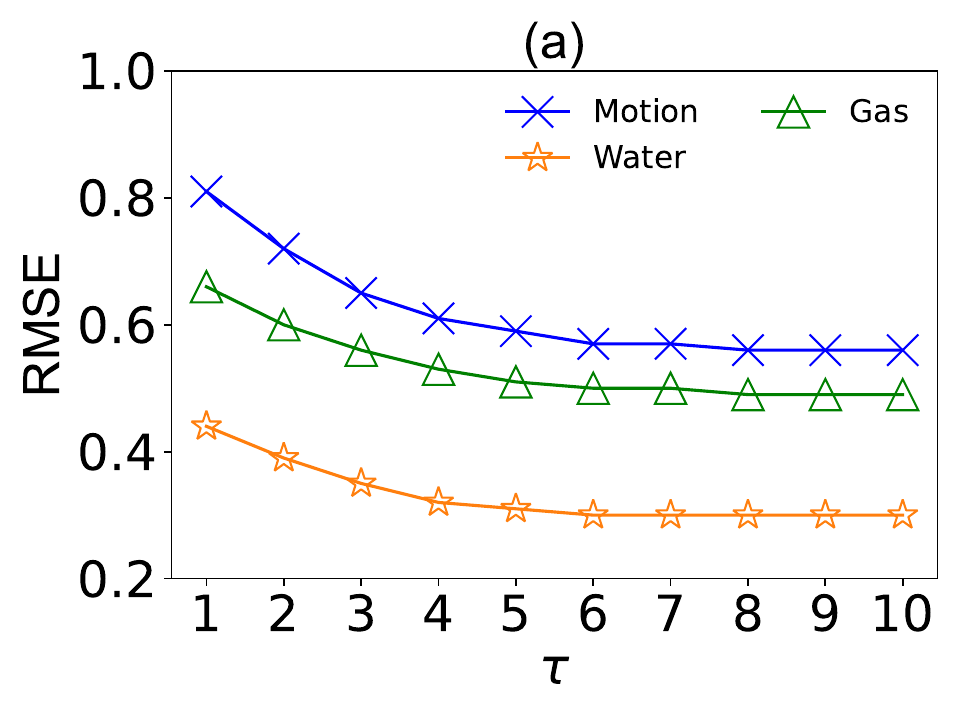}
\end{minipage}
\begin{minipage}[t]{0.234\textwidth}
\centering
\includegraphics[width=\textwidth]{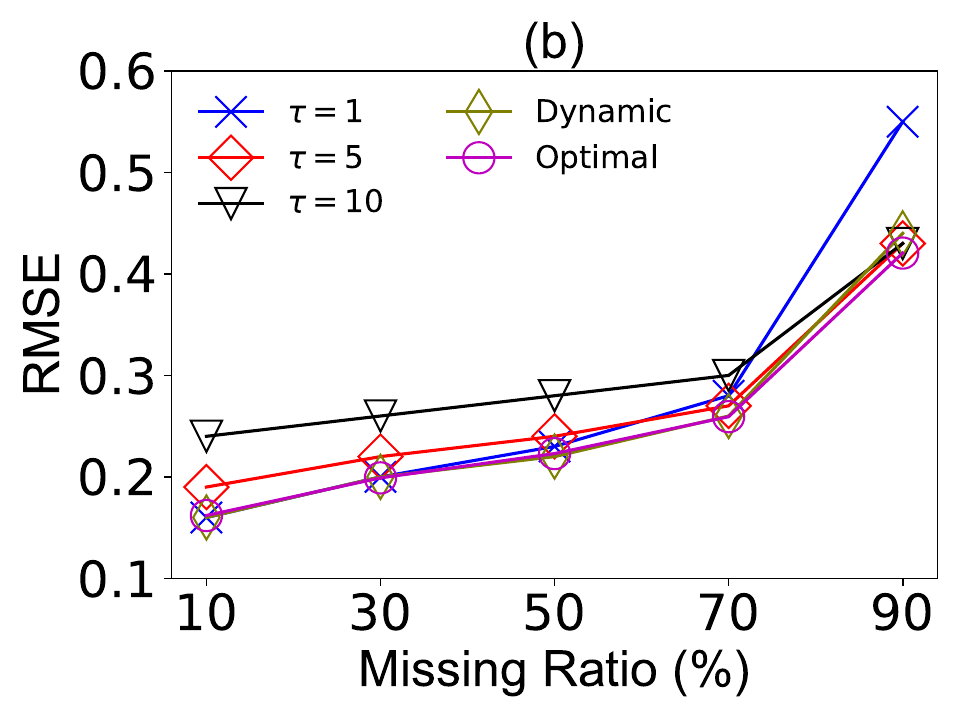}
\end{minipage}
\caption{Effect of $\tau$ strategy.}
\label{fig:Dynamic_tau}
\end{figure}

First, we explore the maximum $\tau$ value, i.e., $\tau_{max}$, for the proposed dynamic strategy. We fix the missing ratio to $0.95$, 
as the higher the window sparsity, the larger the best $\tau$ should be. 
Meanwhile, we vary the $\tau$ from 1 to 10 and report the corresponding imputation error results in Figure~\ref{fig:Dynamic_tau} (a). 
As $\tau$ increases from 1 to 5, the RMSE decreases clearly. A larger $\tau$ means more temporal neighbors with the history of the data stream, which alleviates the adverse effect of high sparsity and thus helps achieve better imputation accuracy. 
However, as $\tau$ keeps increasing, the RMSE decreases only marginally and then remains stable. This is because a very large $\tau$ means taking very distant instances from the history of the stream as neighbors, which may not bring about benefit due to the fading of homophily. 
Even worse, this may introduce noise and impair the imputation accuracy. 
The same trend is observed in all three datasets and therefore we set $\tau_{max}$ to 5 in our experiments. 

Second, we compare our dynamic $\tau$ strategy with a static $\tau$ strategy under varying missing ratios. For the static strategy, we set $\tau$ to 1, 5, and 10. The results of RMSE are shown in Figure~\ref{fig:Dynamic_tau} (b). 
%
The “Optimal” curve presents the RMSE under the optimal $\tau$ value determined through manual efforts. 
Specifically, we vary $\tau$ from a range of values at each missing ratio setting and select the best result of them as optimal. 
The experimental results clearly show that a
static $\tau$ strategy can hardly perform well under varied sparsity levels. 
A small $\tau$ (e.g., $\tau=1$) fails to cope with high data sparsity, while a large $\tau$ (e.g., $\tau=10$) results in the worst accuracy for low sparsity. 
In high-sparsity data, a larger $\tau$ is preferred as it can provide more direct information for imputation. Conversely, in lower data sparsity, a smaller $\tau$ can make homophily exploitation focus on the closest neighbors to obtain more relevant information for imputation. 
In this case, a large $\tau$ may introduce noise from distant instances, which can impair the imputation accuracy. 
Moreover, although $\tau=5$ achieves a relatively stable performance, it is still worse than our dynamic strategy which is very close to the Optimal curve. 
{These results verify the effectiveness of a dynamic $\tau$ strategy.}

\subsection{Case Study}\label{ssec:eva_online_app}

\subsubsection{Indoor Localization with Incomplete Wi-Fi Fingerprints}
The \WiFi{} dataset~\cite{IndoorData} consists of a sequence of Wi-Fi
fingerprints collected in a shopping mall. Each fingerprint represents a
measurement location by a 671-dimensional vector of received signal
strengths, one entry per access point. These fingerprints can be used to
estimate indoor locations~\cite{li2023data}, but 85.6\% of the signal
strength entries in the stream used for this experiment are missing.
Because the missing entries have no ground-truth measurements, we assess
imputation quality indirectly. We apply each imputation method to the
stream and evaluate the resulting fingerprints on the same indoor
localization task. We report localization error in meters and imputation
time in milliseconds.

\subsubsection{Results}
Table~\ref{tab:effect_of_true_missing} shows that \DTFP{} achieves the
lowest localization error at 1.52~m. Compared with \MPIN{}, the most
accurate baseline, \DTFP{} reduces localization error by 5.6\% and
requires about $79\times$ less imputation time (174.3 versus
13,730.1~ms). \WTFP{} has the lowest imputation time at 126.8~ms and
achieves a localization error within 0.01~m of \SAITS{}. The two proposed
methods thus offer a measurable trade-off on this workload: moving from
\WTFP{} to \DTFP{} reduces localization error by 0.36~m at an additional
imputation cost of 47.5~ms.

\begin{table}[!htbp]
    \centering
    \caption{Indoor localization with naturally missing Wi-Fi measurements;
    Lower values are better for both metrics.}
    \label{tab:effect_of_true_missing}
    \footnotesize
    \begin{tabular}{@{}lrrrrr@{}}
        \toprule
        Metric & \WTFP{} & \DTFP{} & \MICE{} & \MPIN{} & \SAITS{} \\
        \midrule
        Localization error (m)
            & 1.88 & \textbf{1.52} & 4.20 & 1.61 & 1.87 \\
        Imputation time (ms)
            & \textbf{126.8} & 174.3 & 41499.6 & 13730.1 & 40354.4 \\
        \bottomrule
    \end{tabular}
\end{table}

\subsection{Performance on Downstream Application with Artificially Created Missing Values.} In this section, we evaluate the effect of data imputation on two online applications: 
(1) Using the \Bafu{} dataset, we monitor the water levels in rivers and launch alerts when the water level is higher than a predefined threshold. 
(2) Using the \Gas{} dataset, we monitor the gas concentration level in the labs and launch alerts in case the gas concentration level is higher than a danger threshold. 
In both applications, if the data stream with missing values is not imputed properly, we would either miss some necessary alerts (i.e., false negatives) or wrongly trigger some unnecessary alerts (i.e., false positives). To consider both false positives and false negatives,
we use F1-score to evaluate the application performance on the data stream imputed by each method. Likewise, we vary the missing ratio from 10\% to 90\% to test the effect of data sparsity since for sparser data streams their missing values are more challenging to impute and thus can cause higher risks in online applications. 
For the alert threshold, we use 90\% quantile values for each dataset, as the absolute thresholds for alerts are unknown in these datasets.

\begin{figure}[!ht]
\centering
\begin{minipage}[t]{0.234\textwidth}
\centering
\includegraphics[width=\textwidth]{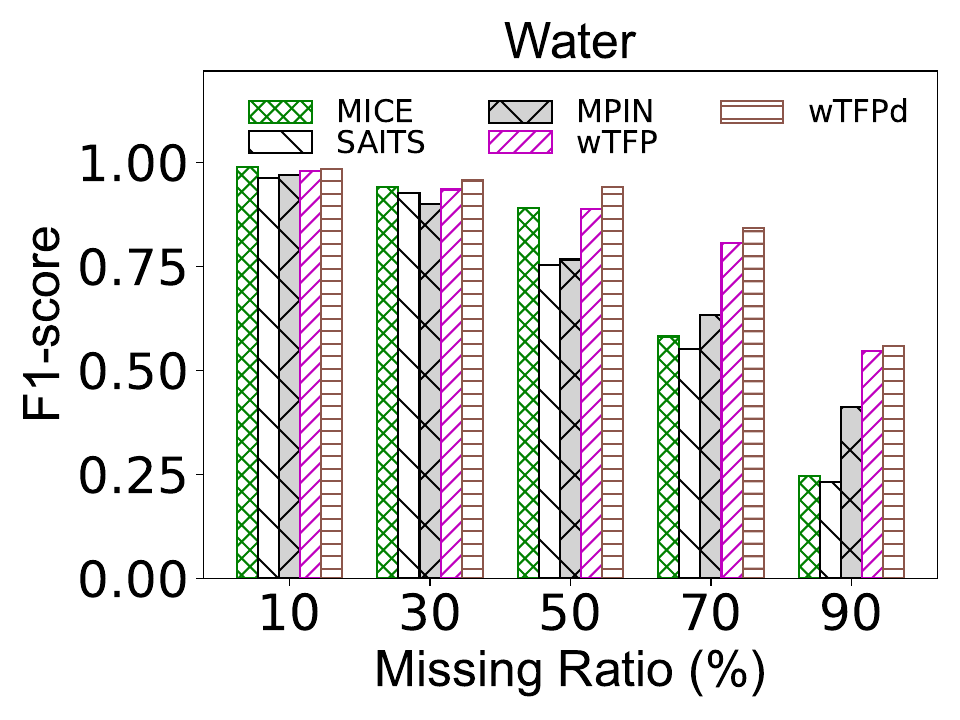}
\end{minipage}
\begin{minipage}[t]{0.234\textwidth}
\centering
\includegraphics[width=\textwidth]{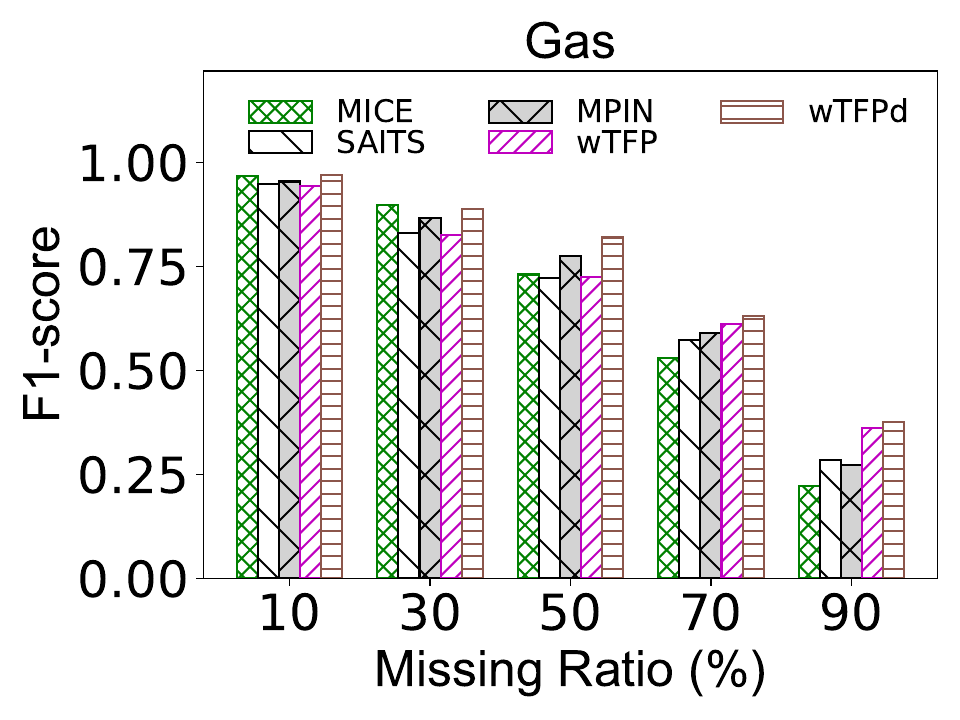}
\end{minipage}
\caption{Effect of Imputation on Downstream Applications (with artificially created missing values)}\label{fig:app_perf_ai_missing}

\end{figure}

The experimental results are shown in Figure~\ref{fig:app_perf_ai_missing}. 
As we can see, \DTFP{} can achieve the highest F1 scores as data sparsity varies, followed by \WTFP{} in most cases. This is because both \WTFP{} and \DTFP{} conduct much more effective data stream imputation than the other imputers for online monitoring applications. Despite a few cases in \Gas{} dataset where \WTFP{}'s F1 score is a little lower than \MICE{} or \MPIN{}, \WTFP{}'s much higher efficiency (see ) still makes it more advantageous than \MICE{} and \MPIN{}.

On the other hand, as the missing ratio increases, all methods' F1-score decreases, which is also consistent to the trend of their imputation accuracy. 

However, it is noteworthy that the discrepancy between our proposals (i.e., \WTFP{} and \DTFP{}) and the other imputers (i.e., \MICE{}, \MPIN{}, and \SAITS{}) enlarge with the increase of missing ratios, which indicates that our proposals are more robust to data sparsity.
Last, compared with \WTFP{}, \DTFP{} results in higher F1-scores in most cases, given that it uses a dynamic $\tau$ strategy that can adapt to different levels of data sparsity.

\subsection{Discussion of Possibility of Spatial Feature Propagation}\label{ssec:discuss_tfp} 
\begin{figure}[!ht]
\centering
\begin{minipage}[t]{0.234\textwidth}
\centering
\includegraphics[width=\textwidth]{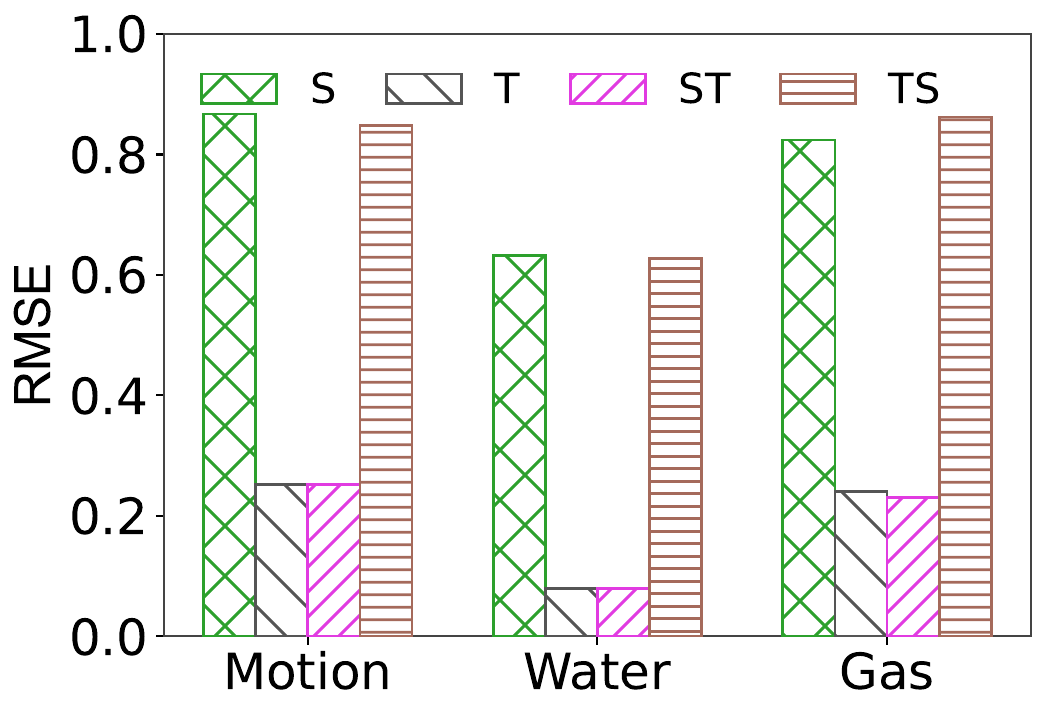}
\end{minipage}
\begin{minipage}[t]{0.234\textwidth}
\centering
\includegraphics[width=\textwidth]{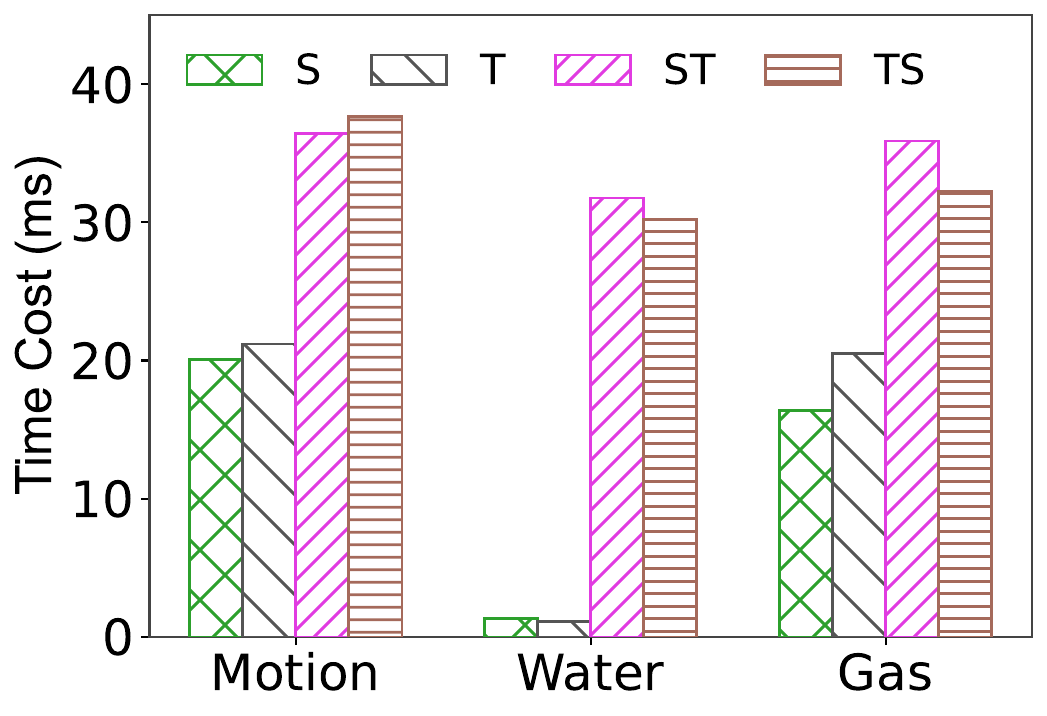}
\end{minipage}
\caption{Effect of Spatial Feature Propagation}\label{fig:effect_st_ts}
\end{figure}

The proposed temporal feature propagation assumes that temporally neighboring instances share homophily, which can be exploited to impute missing values among data instances in the stream. This naturally brings up another question: does there exist homophily in the spatial dimension (i.e., across attributes) and if so, can this be exploited further to improve imputation performance? To explore the potential of spatial feature propagation, we first construct a spatial graph that is based on the similarity distance across attributes. Next, we apply feature propagation on the built spatial graph to impute the missing values of data instances. The experimental results are shown in Figure~\ref{fig:effect_st_ts}. "S" means the spatial feature propagation as mentioned. "T" represents our proposed temporal feature propagation. Particularly, "ST" means that we first apply spatial feature propagation and then apply temporal feature propagation. "TS" is the opposite of "ST" where temporal feature propagation is performed first, followed by spatial feature propagation.

As we can see from Figure~\ref{fig:effect_st_ts}, despite the similar time costs, the imputation accuracy achieved by spatial feature propagation alone (i.e., "S") is much lower than that of our proposed temporal feature propagation (i.e., "T"). This is because the attribute dimensions do not share as much homophily as temporal dimensions did, and thus cannot be exploited by feature propagation for imputing missing values in data instances. Moreover, the compound imputation methods, i.e., "ST" and "TS", have a significant difference in accuracy, where "ST" resembles "T", and "TS" resembles "S". This is because the results of the principled approach of feature propagation have nothing to do with the initially imputed values. Therefore, the results of "ST" is actually the results of the last imputation process, i.e., "T", while the results of "TS" is actually equal to the results of "S". However, both "TS" and "ST" incur much more time costs as an additional feature propagation process has to be performed. Overall, our proposed temporal feature propagation is the best among them.

\section{Related Work}
\label{sec:related}

Following  literature~\cite{khayati2020mind}, we differentiate unbounded data streams and bounded time series. Accordingly,  data stream imputation is online, whereas time series imputation is offline, in a batch mode. 

\smallskip

\noindent\textbf{Online Imputation for Data Streams}.
A simple statistical method replaces missing values with the window mean~\cite{kaiser2014dealing}.
Association rule-based methods~\cite{jiang2007estimating,le2005estimating} exploit correlations among wireless sensors to impute missing readings but cannot handle single or heterogeneous sensors.
KNN-based imputers~\cite{troyanskaya2001missing,zhang2010skif,zhang2012nearest} replace missing values with the mean of the $K$ nearest neighbors. However, identifying such neighbors in sparse streams is challenging, and one-pass averaging limits imputation accuracy.
Top-$K$ case matching~\cite{wellenzohn2017continuous} retrieves the $K$ historical patterns most similar to the current missing pattern, incurring high computational and memory costs due to dynamic programming and extensive history storage.
Multiple imputation by chained equations (\MICE{})~\cite{hastie2009elements} iteratively imputes missing values across dimensions but struggles with high sparsity or dimensionality~\cite{li2023missing}.

An empirical study~\cite{khayati2020mind} shows that most matrix-based methods (e.g.,~\cite{papadimitriou2005streaming,mei2017nonnegative}) are limited to batch imputation due to their typical $\mathcal{O}(n^2)$ time complexity, where $n$ is the number of instances.
For online imputation, incremental singular value decomposition (\textsf{ISVD})~\cite{brand2002incremental} reduces the time complexity to $\mathcal{O}(n)$ at the expense of accuracy.
Incremental centroid decomposition (\textsf{ICD})~\cite{khayati2020orbits} achieves the same time complexity while preserving the accuracy of centroid decomposition (\CD{})~\cite{khayati2014memory}.
However, \textsf{ICD} stores the entire stream, requiring $\mathcal{O}(n)$ space. Both its linear time and space costs can become prohibitive in resource-constrained settings as the stream grows unboundedly ($n \rightarrow \infty$).

The message propagation imputation network (\MPIN{})~\cite{li2023missing} exploits homophily among stream instances for imputation. However, it requires substantial GPU and memory resources for server-based online training, and its performance degrades considerably in resource-constrained settings, as shown in Section~\ref{sec:experiments}.

\smallskip

\noindent\textbf{Batch Imputation for Time Series}.
Matrix-based methods~\cite{khayati2015using,khayati2014memory,yu2016temporal} represent time series as matrices and differ in their decomposition techniques.
Recent neural network-based imputers for multivariate time series are categorized~\cite{wang2024deep} into recurrent neural network (RNN)-based~\cite{che2018recurrent,cao2018brits}, generative adversarial network (GAN)-based~\cite{miao2021generative,luo2018multivariate,luo2019e2gan,liu2019naomi}, graph neural network (GNN)-based~\cite{cini2021multivariate,marisca2022learning}, attention-based~\cite{du2023saits,bansal2021missing}, and diffusion-based~\cite{tashiro2021csdi,liu2023pristi} methods.
Specifically, \BRITS{}~\cite{cao2018brits} treats missing values as variables in a bidirectional RNN and reconstructs them by backpropagating the reconstruction loss on observed values.
GAN-based methods~\cite{miao2021generative,luo2018multivariate,luo2019e2gan,liu2019naomi} employ RNNs as generators and discriminators to learn dependencies between observed and missing values through adversarial training. However, training difficulties such as vanishing gradients may incur high computational costs and unstable imputation results~\cite{wu2023differentiable}.
\textsf{GRIN}~\cite{cini2021multivariate} integrates GNNs and RNNs to capture spatial and temporal correlations but assumes attribute homogeneity, precluding its application to heterogeneous attributes.
\SAITS{}~\cite{du2023saits} adapts the Transformer architecture and employs dual joint learning to improve imputation accuracy. However, its computational and memory demands make it unsuitable for online imputation in resource-constrained settings.
Further discussions of neural network-based imputers are available elsewhere~\cite{wang2024deep}.

Ahmed et al.~\cite{ahmed2022long} propose a Bayesian Gaussian process-based method that accounts for temporal forcing but targets only univariate batch time series.
Adhikari et al.~\cite{adhikari2023lightweight} propose a lightweight window-based framework for imputing extreme missing gaps in IoT sensor data. Their framework targets batch time series, whereas ours accommodates arbitrary missing ratios in continuously evolving data streams.

The above batch methods fall short in our setting for three reasons.
First, they target bounded time series, whereas data streams are unbounded and continuously evolving.
Second, their complex architectures often incur prohibitive computational and memory costs in resource-constrained settings.
Third, adapting them to such settings compromises both efficiency and accuracy, as shown in Section~\ref{sec:experiments}.

\begin{table}[!h]
    \centering
    \caption{Comparison of imputation methods.}
    \label{tab:character_of_imputer}
    \resizebox{\linewidth}{!}{
    \renewcommand{\arraystretch}{0.8}
    \begin{tabular}{@{}c|c|c|c|c|c@{}}
    \toprule
    Imputer & Online & Methodology & Time/Space
    & Lightweight & Optimality \\
    \midrule
    \MEAN{}~\cite{meanImputer}
    & \ding{53} & statistics & low
    & \Checkmark & \ding{53} \\

    \KNN{}~\cite{troyanskaya2001missing}
    & \ding{53} & statistics & low
    & \Checkmark & \ding{53} \\

    \MF{}~\cite{hastie2009elements}
    & \ding{53} & matrix factorization & high
    & \ding{53} & \ding{53} \\

    \MICE{}~\cite{hastie2009elements}
    & \ding{53} & chained equations & medium
    & \ding{53} & \ding{53} \\
    \midrule

    \BRITS{}~\cite{cao2018brits}
    & \ding{53} & RNN & high
    & \ding{53} & \ding{53} \\

    \textsf{GRIN}~\cite{cini2021multivariate}
    & \ding{53} & GNN & very high
    & \ding{53} & \ding{53} \\

    \textsf{SSGAN}~\cite{miao2021generative}
    & \ding{53} & GAN & very high
    & \ding{53} & \ding{53} \\

    \textsf{CSDI}~\cite{tashiro2021csdi}
    & \ding{53} & diffusion & very high
    & \ding{53} & \ding{53} \\

    \SAITS{}~\cite{du2023saits}
    & \ding{53} & attention & high
    & \ding{53} & \ding{53} \\
    \midrule

    \CD{}~\cite{khayati2020orbits}
    & \Checkmark & matrix decomposition & high
    & \ding{53} & \Checkmark \\

    \MPIN{}~\cite{li2023missing}
    & \Checkmark & message propagation & medium
    & \ding{53} & \ding{53} \\

    \WTFP{}/\DTFP{}
    & \Checkmark & feature propagation & low
    & \Checkmark & \Checkmark \\
    \bottomrule
    \end{tabular}
    }
\end{table}

As shown in Table~\ref{tab:character_of_imputer}, 
\WTFP{} and \DTFP{} are the only methods among those compared 
that achieve optimal online imputation with low time and space 
complexities.


\section{Conclusion}\label{sec:conclu}


In this paper, we propose a lightweight imputation framework. It employs a temporal neighbor graph (TNG) to capture homophily among streaming-in data instances and a temporal feature propagation algorithm to exploit homophily among those data instances for imputation. 
The algorithm maintains a small window of the history data stream, provably achieving the same imputation results as if the entire stream is used. 
Moreover, we dynamically adjust the retrospect length of ~TNG according to data density in a window, which further improves imputation accuracy. Extensive experiments on an edge device showed that our proposals outperform competitors in both imputation accuracy and efficiency. 
Moreover, our framework exhibits constant time and space complexity, making it suitable for resource-constrained settings.




\clearpage
\balance
\bibliographystyle{ACM-Reference-Format}
\bibliography{cleaning}

@inproceedings{zhu2003semi,
  author       = {Xiaojin Zhu and
                  Zoubin Ghahramani and
                  John D. Lafferty},
  title        = {Semi-Supervised Learning Using Gaussian Fields and Harmonic Functions},
  booktitle    = {Machine Learning, Proceedings of the Twentieth International Conference
                  {(ICML} 2003), August 21-24, 2003, Washington, DC, {USA}},
  pages        = {912--919},
  publisher    = {{AAAI} Press},
  year         = {2003},
  url          = {http://www.aaai.org/Library/ICML/2003/icml03-118.php}
}

@inproceedings{cao2018brits,
  author       = {Wei Cao and
                  Dong Wang and
                  Jian Li and
                  Hao Zhou and
                  Lei Li and
                  Yitan Li},
  title        = {{BRITS:} Bidirectional Recurrent Imputation for Time Series},
  booktitle    = {Advances in Neural Information Processing Systems 31: Annual Conference on Neural Information Processing Systems 2018, NeurIPS 2018, December 3-8, 2018, Montr{\'{e}}al, Canada},
  pages        = {6776--6786},
  year         = {2018},
  url          = {https://proceedings.neurips.cc/paper/2018/hash/734e6bfcd358e25ac1db0a4241b95651-Abstract.html}
}

@inproceedings{miao2021generative,
  author       = {Xiaoye Miao and
                  Yangyang Wu and
                  Jun Wang and
                  Yunjun Gao and
                  Xudong Mao and
                  Jianwei Yin},
  title        = {Generative Semi-supervised Learning for Multivariate Time Series Imputation},
  booktitle    = {Thirty-Fifth {AAAI} Conference on Artificial Intelligence, {AAAI} 2021, Thirty-Third Conference on Innovative Applications of Artificial Intelligence, {IAAI} 2021, The Eleventh Symposium on Educational Advances in Artificial Intelligence, {EAAI} 2021, Virtual Event, February 2-9, 2021},
  pages        = {8983--8991},
  publisher    = {{AAAI} Press},
  year         = {2021},
  url          = {https://doi.org/10.1609/aaai.v35i10.17086},
  doi          = {10.1609/AAAI.V35I10.17086}
}

@article{cini2021multivariate,
  author       = {Andrea Cini and
                  Ivan Marisca and
                  Cesare Alippi},
  title        = {Multivariate Time Series Imputation by Graph Neural Networks},
  journal      = {CoRR},
  volume       = {abs/2108.00298},
  year         = {2021},
  url          = {https://arxiv.org/abs/2108.00298},
  eprinttype    = {arXiv},
  eprint       = {2108.00298}
}

@inproceedings{khayati2020mind,
  author       = {Mourad Khayati and
                  Alberto Lerner and
                  Zakhar Tymchenko and
                  Philippe Cudr{\'{e}}{-}Mauroux},
  title        = {Mind the Gap: An Experimental Evaluation of Imputation of Missing Values Techniques in Time Series},
  journal      = {Proc. {VLDB} Endow.},
  volume       = {13},
  number       = {5},
  pages        = {768--782},
  year         = {2020},
  url          = {http://www.vldb.org/pvldb/vol13/p768-khayati.pdf},
  doi          = {10.14778/3377369.3377383}
}

@article{bansal2021missing,
  author       = {Parikshit Bansal and
                  Prathamesh Deshpande and
                  Sunita Sarawagi},
  title        = {Missing Value Imputation on Multidimensional Time Series},
  journal      = {Proc. {VLDB} Endow.},
  volume       = {14},
  number       = {11},
  pages        = {2533--2545},
  year         = {2021},
  url          = {http://www.vldb.org/pvldb/vol14/p2533-bansal.pdf},
  doi          = {10.14778/3476249.3476300}
}

@book{hastie2009elements,
  author       = {Trevor Hastie and
                  Robert Tibshirani and
                  Jerome H. Friedman},
  title        = {The Elements of Statistical Learning: Data Mining, Inference, and Prediction, 2nd Edition},
  series       = {Springer Series in Statistics},
  publisher    = {Springer},
  year         = {2009},
  url          = {https://doi.org/10.1007/978-0-387-84858-7},
  doi          = {10.1007/978-0-387-84858-7},
  isbn         = {9780387848570}
}

@article{azur2011multiple,
  title={Multiple imputation by chained equations: What is it and how does it work?},
  author={Azur, Melissa J and Stuart, Elizabeth A and Frangakis, Constantine and Leaf, Philip J},
  journal={Int J Methods Psychiatr Res},
  volume={20},
  number={1},
  pages={40--49},
  year={2011}
}

@article{du2023saits,
  author       = {Wenjie Du and
                  David C{\^{o}}t{\'{e}} and
                  Yan Liu},
  title        = {{SAITS:} Self-attention-based imputation for time series},
  journal      = {Expert Syst. Appl.},
  volume       = {219},
  pages        = {119619},
  year         = {2023},
  url          = {https://doi.org/10.1016/j.eswa.2023.119619},
  doi          = {10.1016/J.ESWA.2023.119619}
}

@inproceedings{rossi2022unreasonable,
  author       = {Emanuele Rossi and
                  Henry Kenlay and
                  Maria I. Gorinova and
                  Benjamin Paul Chamberlain and
                  Xiaowen Dong and
                  Michael M. Bronstein},
  title        = {On the Unreasonable Effectiveness of Feature Propagation in Learning
                  on Graphs With Missing Node Features},
  booktitle    = {Learning on Graphs Conference, LoG 2022, 9-12 December 2022, Virtual
                  Event},
  series       = {Proceedings of Machine Learning Research},
  volume       = {198},
  pages        = {11},
  publisher    = {{PMLR}},
  year         = {2022},
  url          = {https://proceedings.mlr.press/v198/rossi22a.html}
}

@misc{meanImputer,
  author = {},
  title = {SimpleImputer},
  howpublished = "\url{https://scikit-learn.org/stable/modules/generated/sklearn.impute.SimpleImputer.html}",
  year={2026}
}

@article{troyanskaya2001missing,
  author       = {Olga G. Troyanskaya and
                  Michael N. Cantor and
                  Gavin Sherlock and
                  Patrick O. Brown and
                  Trevor Hastie and
                  Robert Tibshirani and
                  David Botstein and
                  Russ B. Altman},
  title        = {Missing value estimation methods for {DNA} microarrays},
  journal      = {Bioinform.},
  volume       = {17},
  number       = {6},
  pages        = {520--525},
  year         = {2001},
  url          = {https://doi.org/10.1093/bioinformatics/17.6.520},
  doi          = {10.1093/BIOINFORMATICS/17.6.520}
}

@article{luo2018multivariate,
  author       = {Yonghong Luo and
                  Xiangrui Cai and
                  Ying Zhang and
                  Jun Xu and
                  Xiaojie Yuan},
  title        = {Multivariate Time Series Imputation with Generative Adversarial Networks},
  booktitle    = {Advances in Neural Information Processing Systems 31: Annual Conference on Neural Information Processing Systems 2018, NeurIPS 2018, December 3-8, 2018, Montr{\'{e}}al, Canada},
  pages        = {1603--1614},
  year         = {2018},
  url          = {https://proceedings.neurips.cc/paper/2018/hash/96b9bff013acedfb1d140579e2fbeb63-Abstract.html}
}

@inproceedings{luo2019e2gan,
  author       = {Yonghong Luo and
                  Ying Zhang and
                  Xiangrui Cai and
                  Xiaojie Yuan},
  title        = {E{\({^2}\)}GAN: End-to-End Generative Adversarial Network for Multivariate Time Series Imputation},
  booktitle    = {Proceedings of the Twenty-Eighth International Joint Conference on Artificial Intelligence, {IJCAI} 2019, Macao, China, August 10-16, 2019},
  pages        = {3094--3100},
  publisher    = {ijcai.org},
  year         = {2019},
  url          = {https://doi.org/10.24963/ijcai.2019/429},
  doi          = {10.24963/IJCAI.2019/429}
}

@article{liu2019naomi,
  author       = {Yukai Liu and
                  Rose Yu and
                  Stephan Zheng and
                  Eric Zhan and
                  Yisong Yue},
  title        = {{NAOMI:} Non-Autoregressive Multiresolution Sequence Imputation},
  booktitle    = {Advances in Neural Information Processing Systems 32: Annual Conference on Neural Information Processing Systems 2019, NeurIPS 2019, December 8-14, 2019, Vancouver, BC, Canada},
  pages        = {11236--11246},
  year         = {2019},
  url          = {https://proceedings.neurips.cc/paper/2019/hash/50c1f44e426560f3f2cdcb3e19e39903-Abstract.html}
}

@inproceedings{jiang2007estimating,
  author       = {Nan Jiang and
                  Le Gruenwald},
  title        = {Estimating Missing Data in Data Streams},
  booktitle    = {Advances in Databases: Concepts, Systems and Applications, 12th International Conference on Database Systems for Advanced Applications, {DASFAA} 2007, Bangkok, Thailand, April 9-12, 2007, Proceedings},
  series       = {Lecture Notes in Computer Science},
  volume       = {4443},
  pages        = {981--987},
  publisher    = {Springer},
  year         = {2007},
  url          = {https://doi.org/10.1007/978-3-540-71703-4\_89},
  doi          = {10.1007/978-3-540-71703-4\_89}
}

@inproceedings{le2005estimating,
  author       = {Mihail Halatchev and
                  Le Gruenwald},
  title        = {Estimating Missing Values in Related Sensor Data Streams},
  booktitle    = {Advances in Data Management 2005, Proceedings of the Eleventh International Conference on Management of Data, January 6, 7, and 8, 2005, Goa, India},
  pages        = {83--94},
  publisher    = {Computer Society of India},
  year         = {2005},
  url          = {http://comad2005.persistent.co.in/COMAD2005Proc/pages083-094.pdf}
}

@inproceedings{zhang2010skif,
  author       = {Peng Zhang and
                  Xingquan Zhu and
                  Jianlong Tan and
                  Li Guo},
  title        = {{SKIF:} a data imputation framework for concept drifting data streams},
  booktitle    = {Proceedings of the 19th {ACM} Conference on Information and Knowledge
                  Management, {CIKM} 2010, Toronto, Ontario, Canada, October 26-30,
                  2010},
  pages        = {1869--1872},
  publisher    = {{ACM}},
  year         = {2010},
  url          = {https://doi.org/10.1145/1871437.1871750},
  doi          = {10.1145/1871437.1871750}
}

@article{zhang2012nearest,
  author       = {Shichao Zhang},
  title        = {Nearest neighbor selection for iteratively kNN imputation},
  journal      = {J. Syst. Softw.},
  volume       = {85},
  number       = {11},
  pages        = {2541--2552},
  year         = {2012},
  url          = {https://doi.org/10.1016/j.jss.2012.05.073},
  doi          = {10.1016/J.JSS.2012.05.073}
}

@article{wellenzohn2017continuous,
  author       = {Kevin Wellenzohn and
                  Michael H. B{\"{o}}hlen and
                  Anton Dign{\"{o}}s and
                  Johann Gamper and
                  Hannes Mitterer},
  title        = {Continuous Imputation of Missing Values in Streams of Pattern-Determining Time Series},
  booktitle    = {Proceedings of the 20th International Conference on Extending Database Technology, {EDBT} 2017, Venice, Italy, March 21-24, 2017},
  pages        = {330--341},
  publisher    = {OpenProceedings.org},
  year         = {2017},
  url          = {https://doi.org/10.5441/002/edbt.2017.30},
  doi          = {10.5441/002/EDBT.2017.30}
}

@article{papadimitriou2005streaming,
  author       = {Spiros Papadimitriou and
                  Jimeng Sun and
                  Christos Faloutsos},
  title        = {Streaming Pattern Discovery in Multiple Time-Series},
  booktitle    = {Proceedings of the 31st International Conference on Very Large Data Bases, Trondheim, Norway, August 30 - September 2, 2005},
  pages        = {697--708},
  publisher    = {{ACM}},
  year         = {2005},
  url          = {http://www.vldb.org/archives/website/2005/program/paper/thu/p697-papadimitriou.pdf}
}

@article{yu2016temporal,
  author       = {Hsiang{-}Fu Yu and
                  Nikhil Rao and
                  Inderjit S. Dhillon},
  title        = {Temporal Regularized Matrix Factorization for High-dimensional Time Series Prediction},
  booktitle    = {Advances in Neural Information Processing Systems 29: Annual Conference on Neural Information Processing Systems 2016, December 5-10, 2016, Barcelona, Spain},
  pages        = {847--855},
  year         = {2016},
  url          = {https://proceedings.neurips.cc/paper/2016/hash/85422afb467e9456013a2a51d4dff702-Abstract.html}
}

@inproceedings{mei2017nonnegative,
  author       = {Jiali Mei and
                  Yohann de Castro and
                  Yannig Goude and
                  Georges H{\'{e}}brail},
  title        = {Nonnegative Matrix Factorization for Time Series Recovery From a Few Temporal Aggregates},
  booktitle    = {Proceedings of the 34th International Conference on Machine Learning, {ICML} 2017, Sydney, NSW, Australia, 6-11 August 2017},
  series       = {Proceedings of Machine Learning Research},
  volume       = {70},
  pages        = {2382--2390},
  publisher    = {{PMLR}},
  year         = {2017},
  url          = {http://proceedings.mlr.press/v70/mei17a.html}
}

@article{khayati2020orbits,
  author       = {Mourad Khayati and
                  Ines Arous and
                  Zakhar Tymchenko and
                  Philippe Cudr{\'{e}}{-}Mauroux},
  title        = {{ORBITS:} Online Recovery of Missing Values in Multiple Time Series Streams},
  journal      = {Proc. {VLDB} Endow.},
  volume       = {14},
  number       = {3},
  pages        = {294--306},
  year         = {2020},
  url          = {http://www.vldb.org/pvldb/vol14/p294-khayati.pdf},
  doi          = {10.5555/3430915.3442429}
}

@article{berti2018discovery,
  author       = {Laure Berti{-}{\'{E}}quille and
                  Hazar Harmouch and
                  Felix Naumann and
                  No{\"{e}}l Novelli and
                  Saravanan Thirumuruganathan},
  title        = {Discovery of Genuine Functional Dependencies from Relational Data with Missing Values},
  journal      = {Proc. {VLDB} Endow.},
  volume       = {11},
  number       = {8},
  pages        = {880--892},
  year         = {2018},
  url          = {http://www.vldb.org/pvldb/vol11/p880-berti-equille.pdf},
  doi          = {10.14778/3204028.3204032}
}

@article{cambronero2017query,
  author       = {Jos{\'{e}} Cambronero and
                  John K. Feser and
                  Micah J. Smith and
                  Samuel Madden},
  title        = {Query Optimization for Dynamic Imputation},
  journal      = {Proc. {VLDB} Endow.},
  volume       = {10},
  number       = {11},
  pages        = {1310--1321},
  year         = {2017},
  url          = {http://www.vldb.org/pvldb/vol10/p1310-feser.pdf},
  doi          = {10.14778/3137628.3137641}
}

@article{che2018recurrent,
  title={Recurrent neural networks for multivariate time series with missing values},
  author={Che, Zhengping and Purushotham, Sanjay and Cho, Kyunghyun and Sontag, David and Liu, Yan},
  journal={Scientific reports},
  volume={8},
  number={1},
  pages={6085},
  year={2018},
  publisher={Nature Publishing Group UK London}
}

@article{abadi2003aurora,
  author       = {Daniel J. Abadi and
                  Donald Carney and
                  Ugur {\c{C}}etintemel and
                  Mitch Cherniack and
                  Christian Convey and
                  Sangdon Lee and
                  Michael Stonebraker and
                  Nesime Tatbul and
                  Stanley B. Zdonik},
  title        = {Aurora: a new model and architecture for data stream management},
  journal      = {{VLDB} J.},
  volume       = {12},
  number       = {2},
  pages        = {120--139},
  year         = {2003},
  url          = {https://doi.org/10.1007/s00778-003-0095-z},
  doi          = {10.1007/S00778-003-0095-Z}
}

@article{mirylenka2015conditional,
  author       = {Katsiaryna Mirylenka and
                  Graham Cormode and
                  Themis Palpanas and
                  Divesh Srivastava},
  title        = {Conditional heavy hitters: detecting interesting correlations in data streams},
  journal      = {{VLDB} J.},
  volume       = {24},
  number       = {3},
  pages        = {395--414},
  year         = {2015},
  url          = {https://doi.org/10.1007/s00778-015-0382-5},
  doi          = {10.1007/S00778-015-0382-5}
}

@article{yoon2019nets,
  author       = {Susik Yoon and
                  Jae{-}Gil Lee and
                  Byung Suk Lee},
  title        = {{NETS:} Extremely Fast Outlier Detection from a Data Stream via Set-Based Processing},
  journal      = {Proc. {VLDB} Endow.},
  volume       = {12},
  number       = {11},
  pages        = {1303--1315},
  year         = {2019},
  url          = {http://www.vldb.org/pvldb/vol12/p1303-yoon.pdf},
  doi          = {10.14778/3342263.3342269}
}

@article{tran2012claro,
  author       = {Thanh T. L. Tran and
                  Liping Peng and
                  Yanlei Diao and
                  Andrew McGregor and
                  Anna Liu},
  title        = {{CLARO:} modeling and processing uncertain data streams},
  journal      = {{VLDB} J.},
  volume       = {21},
  number       = {5},
  pages        = {651--676},
  year         = {2012},
  url          = {https://doi.org/10.1007/s00778-011-0261-7},
  doi          = {10.1007/S00778-011-0261-7}
}

@inproceedings{chen2002multi,
  author       = {Yixin Chen and
                  Guozhu Dong and
                  Jiawei Han and
                  Benjamin W. Wah and
                  Jianyong Wang},
  title        = {Multi-Dimensional Regression Analysis of Time-Series Data Streams},
  booktitle    = {Proceedings of 28th International Conference on Very Large Data Bases, {VLDB} 2002, Hong Kong, August 20-23, 2002},
  pages        = {323--334},
  publisher    = {Morgan Kaufmann},
  year         = {2002},
  url          = {http://www.vldb.org/conf/2002/S10P01.pdf},
  doi          = {10.1016/B978-155860869-6/50036-6}
}

@inproceedings{arous2019recovdb,
  author       = {Ines Arous and
                  Mourad Khayati and
                  Philippe Cudr{\'{e}}{-}Mauroux and
                  Ying Zhang and
                  Martin L. Kersten and
                  Svetlin Stalinlov},
  title        = {RecovDB: Accurate and Efficient Missing Blocks Recovery for Large Time Series},
  booktitle    = {35th {IEEE} International Conference on Data Engineering, {ICDE} 2019, Macao, China, April 8-11, 2019},
  pages        = {1976--1979},
  publisher    = {{IEEE}},
  year         = {2019},
  url          = {https://doi.org/10.1109/ICDE.2019.00218},
  doi          = {10.1109/ICDE.2019.00218}
}

@article{whang2020data,
  author       = {Steven Whang and
                  Jae{-}Gil Lee},
  title        = {Data Collection and Quality Challenges for Deep Learning},
  journal      = {Proc. {VLDB} Endow.},
  volume       = {13},
  number       = {12},
  pages        = {3429--3432},
  year         = {2020},
  url          = {http://www.vldb.org/pvldb/vol13/p3429-whang.pdf},
  doi          = {10.14778/3415478.3415562}
}

@article{ren2019skyline,
  author       = {Weilong Ren and
                  Xiang Lian and
                  Kambiz Ghazinour},
  title        = {Skyline queries over incomplete data streams},
  journal      = {{VLDB} J.},
  volume       = {28},
  number       = {6},
  pages        = {961--985},
  year         = {2019},
  url          = {https://doi.org/10.1007/s00778-019-00577-6},
  doi          = {10.1007/S00778-019-00577-6}
}

@misc{codeRepo,
 author ={},
 title={TFP project: code and datasets},
 howpublished = {\url{https://github.com/XLI-2020/TFP}},
 year={2026}
}

@inproceedings{malekzadeh2019mobile,
  author       = {Mohammad Malekzadeh and
                  Richard G. Clegg and
                  Andrea Cavallaro and
                  Hamed Haddadi},
  title        = {Mobile sensor data anonymization},
  booktitle    = {Proceedings of the International Conference on Internet of Things Design and Implementation, IoTDI 2019, Montreal, QC, Canada, April 15-18, 2019},
  pages        = {49--58},
  publisher    = {{ACM}},
  year         = {2019},
  url          = {https://doi.org/10.1145/3302505.3310068},
  doi          = {10.1145/3302505.3310068}
}

@misc{waterData,
 author ={},
 title={BundesAmt F{\"u}r Umwelt - Swiss Federal Office for the Environment},
 howpublished = {\url{https://www.hydrodaten.admin.ch/en}},
 year={2023}
}

@article{rodriguez2014calibration,
  title={On the calibration of sensor arrays for pattern recognition using the minimal number of experiments},
  author={Rodriguez-Lujan, Irene and Fonollosa, Jordi and Vergara, Alexander and Homer, Margie and Huerta, Ramon},
  journal={Chemometrics and Intelligent Laboratory Systems},
  volume={130},
  pages={123--134},
  year={2014},
  publisher={Elsevier}
}

@article{codecarbon,
  author={Victor Schmidt and Kamal Goyal and Aditya Joshi and Boris Feld and Liam Conell and Nikolas Laskaris and Doug Blank and Jonathan Wilson and Sorelle Friedler and Sasha Luccioni},
  title={{CodeCarbon: Estimate and Track Carbon Emissions from Machine Learning Computing}},
  year={2021},
  howpublished={\url{https://github.com/mlco2/codecarbon}},
  DOI={10.5281/zenodo.4658424},
  publisher={Zenodo},
}

@article{li2023missing,
  author       = {Xiao Li and
                  Huan Li and
                  Hua Lu and
                  Christian S. Jensen and
                  Varun Pandey and
                  Volker Markl},
  title        = {Missing Value Imputation for Multi-attribute Sensor Data Streams via Message Propagation},
  journal      = {Proc. {VLDB} Endow.},
  volume       = {17},
  number       = {3},
  pages        = {345--358},
  year         = {2023},
  url          = {https://www.vldb.org/pvldb/vol17/p345-li.pdf}
}

@article{kaiser2014dealing,
  title={Dealing with Missing Values in Data.},
  author={Kaiser, Ji{\v{r}}{\'\i}},
  journal={Journal of Systems Integration (1804-2724)},
  volume={5},
  number={1},
  year={2014}
}

@inproceedings{brand2002incremental,
  author       = {Matthew Brand},
  title        = {Incremental Singular Value Decomposition of Uncertain Data with Missing
                  Values},
  booktitle    = {Computer Vision - {ECCV} 2002, 7th European Conference on Computer Vision, Copenhagen, Denmark, May 28-31, 2002, Proceedings, Part {I}},
  series       = {Lecture Notes in Computer Science},
  volume       = {2350},
  pages        = {707--720},
  publisher    = {Springer},
  year         = {2002},
  url          = {https://doi.org/10.1007/3-540-47969-4\_47},
  doi          = {10.1007/3-540-47969-4\_47}
}

@inproceedings{khayati2015using,
  author       = {Mourad Khayati and
                  Michael H. B{\"{o}}hlen and
                  Philippe Cudr{\'{e}}{-}Mauroux},
  title        = {Using Lowly Correlated Time Series to Recover Missing Values in Time Series: {A} Comparison Between {SVD} and {CD}},
  booktitle    = {Advances in Spatial and Temporal Databases - 14th International Symposium, {SSTD} 2015, Hong Kong, China, August 26-28, 2015. Proceedings},
  series       = {Lecture Notes in Computer Science},
  volume       = {9239},
  pages        = {237--254},
  publisher    = {Springer},
  year         = {2015},
  url          = {https://doi.org/10.1007/978-3-319-22363-6\_13},
  doi          = {10.1007/978-3-319-22363-6\_13}
}

@inproceedings{khayati2014memory,
  author       = {Mourad Khayati and
                  Michael H. B{\"{o}}hlen and
                  Johann Gamper},
  title        = {Memory-efficient centroid decomposition for long time series},
  booktitle    = {{IEEE} 30th International Conference on Data Engineering, Chicago,
                  {ICDE} 2014, IL, USA, March 31 - April 4, 2014},
  pages        = {100--111},
  publisher    = {{IEEE} Computer Society},
  year         = {2014},
  url          = {https://doi.org/10.1109/ICDE.2014.6816643},
  doi          = {10.1109/ICDE.2014.6816643}
}

@article{wang2024deep,
  author       = {Jun Wang and
                  Wenjie Du and
                  Wei Cao and
                  Keli Zhang and
                  Wenjia Wang and
                  Yuxuan Liang and
                  Qingsong Wen},
  title        = {Deep Learning for Multivariate Time Series Imputation: {A} Survey},
  journal      = {CoRR},
  volume       = {abs/2402.04059},
  year         = {2024},
  url          = {https://doi.org/10.48550/arXiv.2402.04059},
  doi          = {10.48550/ARXIV.2402.04059},
  eprinttype    = {arXiv},
  eprint       = {2402.04059}
}

@article{wu2023differentiable,
  author       = {Yangyang Wu and
                  Jun Wang and
                  Xiaoye Miao and
                  Wenjia Wang and
                  Jianwei Yin},
  title        = {Differentiable and Scalable Generative Adversarial Models for Data Imputation},
  journal      = {{IEEE} Trans. Knowl. Data Eng.},
  volume       = {36},
  number       = {2},
  pages        = {490--503},
  year         = {2024},
  url          = {https://doi.org/10.1109/TKDE.2023.3293129},
  doi          = {10.1109/TKDE.2023.3293129}
}

@article{marisca2022learning,
  author       = {Ivan Marisca and
                  Andrea Cini and
                  Cesare Alippi},
  title        = {Learning to Reconstruct Missing Data from Spatiotemporal Graphs with Sparse Observations},
  booktitle    = {Advances in Neural Information Processing Systems 35: Annual Conference on Neural Information Processing Systems 2022, NeurIPS 2022, New Orleans, LA, USA, November 28 - December 9, 2022},
  year         = {2022},
  url          = {http://papers.nips.cc/paper\_files/paper/2022/hash/cf70320e93c08b39b1b29a348097a376-Abstract-Conference.html}
}

@article{tashiro2021csdi,
  author       = {Yusuke Tashiro and
                  Jiaming Song and
                  Yang Song and
                  Stefano Ermon},
  title        = {{CSDI:} Conditional Score-based Diffusion Models for Probabilistic Time Series Imputation},
  booktitle    = {Advances in Neural Information Processing Systems 34: Annual Conference on Neural Information Processing Systems 2021, NeurIPS 2021, December 6-14, 2021, virtual},
  pages        = {24804--24816},
  year         = {2021},
  url          = {https://proceedings.neurips.cc/paper/2021/hash/cfe8504bda37b575c70ee1a8276f3486-Abstract.html}
}

@inproceedings{liu2023pristi,
  author       = {Mingzhe Liu and
                  Han Huang and
                  Hao Feng and
                  Leilei Sun and
                  Bowen Du and
                  Yanjie Fu},
  title        = {PriSTI: {A} Conditional Diffusion Framework for Spatiotemporal Imputation},
  booktitle    = {39th {IEEE} International Conference on Data Engineering, {ICDE} 2023, Anaheim, CA, USA, April 3-7, 2023},
  pages        = {1927--1939},
  publisher    = {{IEEE}},
  year         = {2023},
  url          = {https://doi.org/10.1109/ICDE55515.2023.00150},
  doi          = {10.1109/ICDE55515.2023.00150}
}

@misc{conf_kafka,
 author ={},
  howpublished = "\url{https://github.com/confluentinc/confluent-kafka-python}",
 year={2026}
}

@misc{rode2016sensors,
  title={Sensors in the stream: the high-frequency wave of the present},
  author={Rode, Michael and Wade, Andrew J and Cohen, Matthew J and Hensley, Robert T and Bowes, Michael J and Kirchner, James W and Arhonditsis, George B and Jordan, Phil and Kronvang, Brian and Halliday, Sarah J and others},
  year={2016},
  publisher={ACS Publications}
}

@article{zhu2002learning,
  title={Learning from labeled and unlabeled data with label propagation},
  author={Zhu, Xiaojin and Ghahramani, Zoubin},
  journal={ProQuest number: information to all users},
  year={2002},
  publisher={Citeseer}
}

@inproceedings{li2023data,
  author       = {Xiao Li and
                  Huan Li and
                  Harry Kai{-}Ho Chan and
                  Hua Lu and
                  Christian S. Jensen},
  title        = {Data Imputation for Sparse Radio Maps in Indoor Positioning},
  booktitle    = {39th {IEEE} International Conference on Data Engineering, {ICDE} 2023, Anaheim, CA, USA, April 3-7, 2023},
  pages        = {2235--2248},
  publisher    = {{IEEE}},
  year         = {2023},
  url          = {https://doi.org/10.1109/ICDE55515.2023.00173},
  doi          = {10.1109/ICDE55515.2023.00173}
}

@book{upton2016raspberry,
  title={Raspberry Pi user guide},
  author={Upton, Eben and Halfacree, Gareth},
  year={2016},
  publisher={John Wiley \& Sons}
}

@misc{confcloud,
 author ={},
 title={Confluent cloud},
 howpublished = {\url{https://www.confluent.io/confluent-cloud/}},
 year={2025}
}

@inproceedings{sakib2016intelligent,
  title={An intelligent flood monitoring system for Bangladesh using wireless sensor network},
  author={Sakib, Syed Nazmus and Ane, Tanjea and Matin, Nafisa and Kaiser, M Shamim},
  booktitle={2016 5th international conference on informatics, electronics and vision (ICIEV)},
  pages={979--984},
  year={2016},
  organization={IEEE}
}

@inproceedings{fairuz2020real,
  title={Real-time flood monitoring system using Raspberry Pi},
  author={Fairuz, MFM and Rejab, MRA and Farook, Rohani and Hanah, Aznor and Rashid, N and Rifaat, MNM},
  booktitle={IOP Conference Series: Materials Science and Engineering},
  volume={932},
  number={1},
  pages={012070},
  year={2020},
  organization={IOP Publishing}
}

@inproceedings{jamadagni2019gas,
  title={Gas leakage and fire detection using raspberry Pi},
  author={Jamadagni, Sourabh and Sankpal, Priyanka and Patil, Shwetali and Chougule, Nikita and Gurav, Shailesh},
  booktitle={2019 3rd International conference on computing methodologies and communication (ICCMC)},
  pages={495--497},
  year={2019},
  organization={IEEE}
}

@article{ahmed2022long,
  title={Long gaps missing iot sensors time series data imputation: a bayesian gaussian approach},
  author={Ahmed, Hassan M and Abdulrazak, Bessam and Blanchet, F Guillaume and Aloulou, Hamdi and Mokhtari, Mounir},
  journal={IEEE Access},
  volume={10},
  pages={116107--116119},
  year={2022},
  publisher={IEEE}
}

@article{adhikari2023lightweight,
  title={A lightweight-window-portion-based multiple imputation for extreme missing gaps in iot systems},
  author={Adhikari, Deepak and Jiang, Wei and Zhan, Jinyu and Assefa, Maregu and Khorshidi, Hadi A and Aickelin, Uwe and Rawat, Danda B},
  journal={IEEE Internet of Things Journal},
  volume={11},
  number={3},
  pages={3676--3689},
  year={2023},
  publisher={IEEE}
}

@misc{IndoorData,
 author ={},
 title={indoor-location-navigation-data},
 howpublished = {\url{https://www.kaggle.com/competitions/indoor-location-navigation/data}},
 year={2026}
}

\clearpage
\balance
\appendix

\end{document}